\documentclass[onecolumn]{IEEEtran}
\usepackage{amsmath,amssymb,amsthm,bm,graphicx,tikz}
\usepackage{enumitem}
\usepackage{tabulary}
\usepackage{multirow}
\usepackage[noadjust]{cite}
\usepackage[linesnumbered,ruled]{algorithm2e}
\usepackage{hyperref}
\usepackage{cleveref}

\newtheorem{theorem}{Theorem}[section]
\newtheorem{lemma}{Lemma}[section]
\newtheorem{proposition}{Proposition}[section]
\newtheorem{corollary}{Corollary}[section]
\newtheorem{observation}{Observation}[section]
\crefname{observation}{Observation}{Observations}

\theoremstyle{definition} 
\newtheorem{definition}{Definition}[section]
\newtheorem{construction}{Construction}[section]

\newtheorem{example}{Example}[section]

\newcommand\nc\newcommand
\nc{\cA}{\mathcal{A}}\nc{\cB}{\mathcal{B}}\nc{\cC}{\mathcal{C}}\nc{\cD}{\mathcal{D}}
\nc{\cE}{\mathcal{E}}\nc{\cF}{\mathcal{F}}\nc{\cG}{\mathcal{G}}\nc{\cH}{\mathcal{H}}
\nc{\cI}{\mathcal{I}}\nc{\cJ}{\mathcal{J}}\nc{\cK}{\mathcal{K}}\nc{\cL}{\mathcal{L}}
\nc{\cM}{\mathcal{M}}\nc{\cN}{\mathcal{N}}\nc{\cO}{\mathcal{O}}\nc{\cP}{\mathcal{P}}
\nc{\cQ}{\mathcal{Q}}\nc{\cR}{\mathcal{R}}\nc{\cS}{\mathcal{S}}\nc{\cT}{\mathcal{T}}
\nc{\cU}{\mathcal{U}}\nc{\cV}{\mathcal{V}}\nc{\cW}{\mathcal{W}}\nc{\cX}{\mathcal{X}}
\nc{\cY}{\mathcal{Y}}\nc{\cZ}{\mathcal{Z}}

\nc{\bba}{\mathbf{a}}\nc{\bbb}{\mathbf{b}}\nc{\bbc}{\mathbf{c}}\nc{\bbd}{\mathbf{d}}
\nc{\bbe}{\mathbf{e}}\nc{\bbf}{\mathbf{f}}\nc{\bbg}{\mathbf{g}}\nc{\bbh}{\mathbf{h}}
\nc{\bbi}{\mathbf{i}}\nc{\bbj}{\mathbf{j}}\nc{\bbk}{\mathbf{k}}\nc{\bbl}{\mathbf{l}}
\nc{\bbm}{\mathbf{m}}\nc{\bbn}{\mathbf{n}}\nc{\bbo}{\mathbf{o}}\nc{\bbp}{\mathbf{p}}
\nc{\bbq}{\mathbf{q}}\nc{\bbr}{\mathbf{r}}\nc{\bbs}{\mathbf{s}}\nc{\bbt}{\mathbf{t}}
\nc{\bbu}{\mathbf{u}}\nc{\bbv}{\mathbf{v}}\nc{\bbw}{\mathbf{w}}\nc{\bfx}{\mathbf{x}}
\nc{\bby}{\mathbf{y}}\nc{\bbz}{\mathbf{z}}

\nc{\bbA}{\mathbf{A}}\nc{\bbB}{\mathbf{B}}\nc{\bbC}{\mathbf{C}}\nc{\bbD}{\mathbf{D}}
\nc{\bbE}{\mathbf{E}}\nc{\bbF}{\mathbf{F}}\nc{\bbG}{\mathbf{G}}\nc{\bbH}{\mathbf{H}}
\nc{\bbI}{\mathbf{I}}\nc{\bbJ}{\mathbf{J}}\nc{\bbK}{\mathbf{K}}\nc{\bbL}{\mathbf{L}}
\nc{\bbM}{\mathbf{M}}\nc{\bbN}{\mathbf{N}}\nc{\bbO}{\mathbf{O}}\nc{\bbP}{\mathbf{P}}
\nc{\bbQ}{\mathbf{Q}}\nc{\bbR}{\mathbf{R}}\nc{\bbS}{\mathbf{S}}\nc{\bbT}{\mathbf{T}}
\nc{\bbU}{\mathbf{U}}\nc{\bbV}{\mathbf{V}}\nc{\bbW}{\mathbf{W}}\nc{\bfX}{\mathbf{X}}
\nc{\bbY}{\mathbf{Y}}\nc{\bbZ}{\mathbf{Z}}

\nc{\sA}{\mathsf{A}}\nc{\sB}{\mathsf{B}}\nc{\sC}{\mathsf{C}}\nc{\sD}{\mathsf{D}}
\nc{\sE}{\mathsf{E}}\nc{\sF}{\mathsf{F}}\nc{\sG}{\mathsf{G}}\nc{\sH}{\mathsf{H}}
\nc{\sI}{\mathsf{I}}\nc{\sJ}{\mathsf{J}}\nc{\sK}{\mathsf{K}}\nc{\sL}{\mathsf{L}}
\nc{\sM}{\mathsf{M}}\nc{\sN}{\mathsf{N}}\nc{\sO}{\mathsf{O}}\nc{\sP}{\mathsf{P}}
\nc{\sQ}{\mathsf{Q}}\nc{\sR}{\mathsf{R}}\nc{\sS}{\mathsf{S}}\nc{\sT}{\mathsf{T}}
\nc{\sU}{\mathsf{U}}\nc{\sV}{\mathsf{V}}\nc{\sW}{\mathsf{W}}\nc{\sX}{\mathsf{X}}
\nc{\sY}{\mathsf{Y}}\nc{\sZ}{\mathsf{Z}}

\nc{\bma}{\bm{a}}\nc{\bmb}{\bm{b}}\nc{\bmc}{\bm{c}}\nc{\bmd}{\bm{d}}
\nc{\bme}{\bm{e}}\nc{\bmf}{\bm{f}}\nc{\bmg}{\bm{g}}
\nc{\bmh}{\bm{h}}\nc{\bmi}{\bm{i}}\nc{\bmj}{\bm{j}}
\nc{\bmk}{\bm{k}}\nc{\bml}{\bm{l}}\nc{\bmm}{\bm{m}}
\nc{\bmn}{\bm{n}}\nc{\bmo}{\bm{o}}\nc{\bmp}{\bm{p}}
\nc{\bmq}{\bm{q}}\nc{\bmr}{\bm{r}}\nc{\bms}{\bm{s}}
\nc{\bmt}{\bm{t}}\nc{\bmu}{\bm{u}}\nc{\bmv}{\bm{v}}
\nc{\bmw}{\bm{w}}\nc{\bmx}{\bm{x}}\nc{\bmy}{\bm{y}}
\nc{\bmz}{\bm{z}}

\nc{\bmA}{\bm{A}}\nc{\bmB}{\bm{B}}\nc{\bmC}{\bm{C}}
\nc{\bmD}{\bm{D}}\nc{\bmE}{\bm{E}}\nc{\bmF}{\bm{F}}
\nc{\bmG}{\bm{G}}\nc{\bmH}{\bm{H}}\nc{\bmI}{\bm{I}}
\nc{\bmJ}{\bm{J}}\nc{\bmK}{\bm{K}}\nc{\bmL}{\bm{L}}
\nc{\bmM}{\bm{M}}\nc{\bmN}{\bm{N}}\nc{\bmO}{\bm{O}}
\nc{\bmP}{\bm{P}}\nc{\bmQ}{\bm{Q}}\nc{\bmR}{\bm{R}}
\nc{\bmS}{\bm{S}}\nc{\bmT}{\bm{T}}\nc{\bmU}{\bm{U}}
\nc{\bmV}{\bm{V}}\nc{\bmW}{\bm{W}}\nc{\bmX}{\bm{X}}
\nc{\bmY}{\bm{Y}}\nc{\bmZ}{\bm{Z}}

\nc{\bmalpha}{\bm{\alpha}}\nc{\bmbeta}{\bm{\beta}}\nc{\bmgamma}{\bm{\gamma}}

\newcommand{\val}{\operatorname{val}}
\newcommand{\mathset}[1]{\left\{#1\right\}}
\newcommand{\multiset}[1]{\left\{\left\{#1\right\}\right\}}
\newcommand{\abs}[1]{ \left|#1\right|}
\newcommand{\ceilenv}[1]{\left\lceil #1 \right\rceil}
\newcommand{\floorenv}[1]{\left\lfloor #1 \right\rfloor}
\newcommand{\parenv}[1]{\left( #1 \right)}
\newcommand{\sparenv}[1]{\left[ #1 \right]}

\newcommand{\lwt}[1]{\mathsf{wt}_{L_1}\left(#1\right)}

\newcommand{\temp}{\mathsf{temp}}
\newcommand{\Enc}{\mathsf{Enc}}
\newcommand{\Dec}{\mathsf{Dec}}
\newcommand{\Read}{\mathsf{Read}}
\newcommand{\dig}{\operatorname{dig}}

\allowdisplaybreaks[2]
\title{Optimal $t$-Burst Edit Correcting Codes}
\author{Zuo~Ye, Yubo Sun and Gennian~Ge%
\thanks{This research is supported by the National Key Research and Development Program of China under Grant 2025YFC3409900, the National Natural Science Foundation of China under Grant 12231014 and Grant 12501466, the China Postdoctoral Science Foundation under Grant Numbers 2026M802862, 2026M802863 and BX2026006, and Beijing Scholars Program.%

Z. Ye and Y. Sun are with the Institute of Mathematics and Interdisciplinary Sciences, Xidian University, Xi'an 710126, China. Emails: yezuo@xidian.edu.cn, sunyubo@xidian.edu.cn%

G. Ge is with the School of Mathematical Sciences, Capital Normal University, Beijing 100048, China. Email: gnge@zju.edu.cn.
}
}

\begin{document}
\maketitle

\begin{abstract}
We study $q$-ary codes that correct one $t$-burst edit: a $t$-burst deletion, a $t$-burst insertion, or a $t$-burst substitution. For every fixed $q\ge2$, $t\ge1$, and $n>t$, we construct a $q$-ary length-$n$ code with at most $\log n+O_{q,t}(1)$ redundant bits. This redundancy is optimal up to an $O_{q,t}(1)$ term for sufficiently large $n$. To the best of our knowledge, the only previous construction attaining this redundancy is the one given for $q=2$ and $t=1$ by Levenshtein in the 1960s. We also give a systematic construction for every prescribed message length $m>t$. Its redundancy is $\log n+O_{q,t}(1)$ bits at its resulting codeword length $n$.
\end{abstract}


\section{Introduction}
For integers $q\ge2$ and $t\ge1$, let
$\Sigma_q=\{0,1,\ldots,q-1\}$ be the $q$-ary alphabet. One \emph{$t$-burst edit} applies one of the following operations to a sequence over $\Sigma_q$: delete exactly $t$ consecutive symbols, insert exactly $t$ symbols at one position, or replace a substring of length $t$ by another substring of length $t$. The replacement may leave some or all of the symbols unchanged. Let $\Sigma_q^n$ be the set of all sequences of length $n$ over $\Sigma_q$. A nonempty set $\cC\subseteq\Sigma_q^n$ is called a $t$-burst edit correcting code if no two distinct sequences in $\cC$ can produce a common output under such one operation. When $t=1$, it is also referred to as a single-edit correcting code. An insertion or deletion shifts the indices of the symbols that follow it, which makes recovery more difficult than correcting substitutions alone. A fundamental theoretical question is: what is the minimum redundancy achievable for correcting a $t$-burst edit?

Insertions, deletions, and substitutions occur in communication and storage systems. Timing defects and packet losses can cause bursts of insertions or deletions \cite{Schoeny2017IT}. DNA-based data storage provides another motivation for studying these errors. DNA synthesis and sequencing can introduce insertions, deletions, and substitutions \cite{Heckel2019DNA}. Park \emph{et al.} reported that some sequences read from stored DNA were missing several consecutive symbols of the original sequence \cite{Park2025DNA}. These observations motivate the study of errors concentrated in a short region. The $t$-burst edit error model describes one form of such errors. 

The study of $t$-burst edit correcting codes dates back to Levenshtein's work in the 1960s \cite{Levenshtein1966}. He constructed a binary single-edit correcting code with $\log n+O(1)$ redundant bits\footnote{In this paper, $\log$ is the base-$2$ logarithm, and redundancy is measured in bits.}. In 1999, Saowapa, Kaneko, and Fujiwara gave a systematic encoder for Levenshtein's code \cite{Saowapa1999}.

For the quaternary alphabet, Cai \emph{et al.} constructed single-edit correcting codes and efficient encoders with redundancy $\log n+\log\log n+O(1)$ \cite[Theorems~6 and~7]{Cai2021SingleEdit}. Their construction uses local sum balance: for a chosen integer $L$, the sum of the symbols in every substring of length $k\ge L$ lies strictly between $k$ and $2k$. This condition helps locate an error within a short interval. The encoder first maps the message into a sequence satisfying a stronger balance condition. This step adds encoding operations and imposes length requirements \cite[Proposition~5 and Theorem~7]{Cai2021SingleEdit}.
Later, Gabrys \emph{et al.} used weighted VT sketches and run constraints to obtain quaternary single-edit correcting codes with redundancy $\log n+\log\log n+7+o(1)$ \cite[Theorem~1]{Gabrys2023IT}. Their linear-time encoder achieves redundancy $\log n+3\log\log n+o(\log\log n)$ \cite[Section~III-F]{Gabrys2023IT}.

For any fixed $q,t\ge2$, Sun and Ge gave three different constructions using weighted sums of VT checks \cite{SunGeburstedit2025IT}. The first two use run-length-limited (RLL) or local bit-count constraints and have redundancy $\log n+(t\log q-1)\log\log n+O_{q,t}(1)$ \cite[Theorems~10 and~11]{SunGeburstedit2025IT}. Their third construction uses strong local balance and hass redundancy $\log n+\log\log n+O_{q,t}(1)$ \cite[Theorem~12]{SunGeburstedit2025IT}. Encoding and decoding are discussed in \cite[Section~VI-B]{SunGeburstedit2025IT}.

More recently, Nguyen \emph{et al.} used a balanced unary transformation for nonbinary single-edit correction. Their construction bounds the length of substrings containing no zero and has redundancy $\log n+2\log\log n+O_q(1)$ \cite[Theorem~2]{Nguyen2026ISIT}. An efficient encoder is outlined in \cite[Section~III-C]{Nguyen2026ISIT}. Table~\ref{tab_previousresults} summarizes these results and the constructions in this paper.

\begin{table}[!t]
\centering
\caption{Results on $t$-Burst Edit Correcting Codes in $\Sigma_q^n$. Redundancies are stated for fixed $q,t$ and sufficiently large $n$. The last column indicates whether the cited reference gives or outlines an efficient encoder achieving the stated redundancy.}
\label{tab_previousresults}
\small
\begin{tabulary}{\textwidth}{C|C|C|c}
\hline\hline
Parameters & Redundancy in bits & Reference& Efficient encoder \\
\hline
$q=2$, $t=1$ & $\log n+O(1)$ &\cite[Theorem~2]{Levenshtein1966}&In \cite{Saowapa1999}\\
\hline
\multirow{4}{*}{$q=4$, $t=1$} & $\log n+\log\log n+14$ &\cite[Theorems~6]{Cai2021SingleEdit}&No\\
\cline{2-4}
&$\log n+\log\log n+19$ &\cite[Theorems~7]{Cai2021SingleEdit}&Yes\\
\cline{2-4}
& $\log n+\log\log n+8$ &\cite[Theorem~1]{Gabrys2023IT}& No\\
\cline{2-4}
& $\log n+3\log\log n+o(\log\log n)$ &\cite[Section~III-F]{Gabrys2023IT}&Yes\\
\hline
fixed $q,t\ge2$&$\log n+(t\log q-1)\log\log n+O_{q,t}(1)$&\cite[Therems~10\&11]{SunGeburstedit2025IT}&Yes\\
\hline
fixed $q,t\ge2$ & $\log n+\log\log n+O_{q,t}(1)$ &\cite[Theorem~12]{SunGeburstedit2025IT}& Yes\\
\hline
fixed $q\ge2$ and $t=1$&$\log n+2\log\log n+O_{q}(1)$&\cite[Section III]{Nguyen2026ISIT}&Yes\\
\hline
\multirow{2}{*}{fixed $q\ge2$ and $t\ge1$}& $\log n+O_{q,t}(1)$ &\textbf{\Cref{cor_thecode}}&No\\
\cline{2-4}
&$\log n+O_{q,t}(1)$ &\textbf{\Cref{sec_systematiccode}}&Yes\\
\hline\hline
\end{tabulary}
\end{table}

\subsection{Our Contribution and Idea}
In this paper, we continue the study of $q$-ary $t$-burst edit correcting codes of length $n$, where $q\ge2$ and $t\ge1$ are fixed. Our contributions are as follows.
\begin{itemize}
    \item For every $n>t$, we construct a code in $\Sigma_q^n$ with redundancy at most $\log n+O_{q,t}(1)$.
    \item For every prescribed message length $m>t$, we give a systematic encoder with redundancy $\log m+O_{q,t}(1)$. If $n$ denotes its resulting codeword length, this is also $\log n+O_{q,t}(1)$.
\end{itemize}
Since any such code must correct one substitution, the usual sphere-packing bound gives redundancy at least $\log(1+n(q-1))$. Thus, for fixed $q,t$, the redundancy of each construction differs from the minimum possible redundancy by at most an additive constant depending only on $q,t$.

Our basic idea is developed in \Cref{sec_sufficondition}. We start with two sequences $\bmx^{(1)},\bmx^{(2)}\in\Sigma_q^n$ that can produce a common output. We seek a sketch, that is, a map $\mathsf{S}_n$ assigning check values to each sequence, such that equal sketches force these two sequences to be equal. To that end, we first partition every sequence $\bmx\in\Sigma_q^n$ into blocks of length $t$ (padding the last block with zeros when necessary), and then represent each block by one symbol over $\Sigma_Q$ where $Q=q^t$. In this way, $\bmx$ is transformed to a sequence $\bmX$ in $\Sigma_Q^{\ceilenv{n/t}}$, which we called the $t$-grouped sequence of $\bmx$. Since $n$ and $t$ are known, $\bmX$ uniquely determines $\bmx$. Thus, it is enough to prove $\bmX^{(1)}=\bmX^{(2)}$, where $\bmX^{(1)}$ and $\bmX^{(2)}$ are the $t$ grouped sequences of $\bmx^{(1)}$ and $\bmx^{(2)}$, respectively.

For each sequence $\bmX$ in $\Sigma_Q^N$ with $N\ge1$, we define two sequences $g(\bmX)=g_1(\bmX)\cdots g_N(\bmX)g_{N+1}(\bmX)\in\mathbb{Z}^{N+1}$ and  $h(\bmX)=h_1(\bmX)\cdots h_N(\bmX)h_{N+1}(\bmX)\in\mathbb{Z}^{N+1}$. Let $\cM_g(\bmX)$ be the multiset $\multiset{g_1(\bmX),\ldots,g_N(\bmX)}$, and $\cM_h(\bmX)$ be the multiset $\multiset{h_1(\bmX),\ldots,h_N(\bmX)}$. It turns out that $\bmX$ is determined by either of $\cM_g(\bmX)$ and $\cM_h(\bmX)$. Therefore, the problem boils down to proving $\cM_g\parenv{\bmX^{(1)}}=\cM_g\parenv{\bmX^{(2)}}$ or $\cM_h\parenv{\bmX^{(1)}}=\cM_h\parenv{\bmX^{(2)}}$.

Since $\bmx^{(1)}$ and $\bmx^{(2)}$ share a common output, it is reasonable to deem that $\cM_g\parenv{\bmX^{(1)}}$ and $\cM_g\parenv{\bmX^{(2)}}$ are very ``close", or $\cM_h\parenv{\bmX^{(1)}}$ and $\cM_h\parenv{\bmX^{(2)}}$ are very ``close". \Cref{lem_multisetgh} shows that it is indeed the case if $g_{\ceilenv{n/t}+1}\parenv{\bmX^{(1)}}/Q\equiv g_{\ceilenv{n/t}+1}\parenv{\bmX^{(2)}}/Q\pmod{5}$. Consequently, to make $\bmx^{(1)}=\bmx^{(2)}$, it suffices to make two smaller multisets of integers equal, where \Cref{cor_powersum} plays its role. Now our goal is to construct a sketch $\mathsf{S}_n$ such that if $\bmx^{(1)}$ and $\bmx^{(2)}$ can produce a common output and $\mathsf{S}_n\parenv{\bmx^{(1)}}=\mathsf{S}_n\parenv{\bmx^{(2)}}$, then these two small multisets satisfy the conditions in \Cref{cor_powersum}. See \Cref{sec_sufficondition,sec_construction} for the detail.

For systematic codes, the codeword is $\bmu\,0^t1\,\Phi_m(\bmu)$, where $\bmu$ is the length-$m$ message and $\Phi_m(\bmu)$ stores the sketch of $\bmu$. The marker $0^t1$ has length $t+1$, so one burst can not affect both the message and the sketch suffix. The marker and the checks in the suffix allow the decoder to choose between two procedures. It either reads the first $m$ received symbols as the message or extracts a suitable received prefix together with an unchanged suffix carrying the sketch. In the latter case, it searches for length-$m$ messages that could produce the selected prefix under one $t$-burst edit and selects the unique one whose sketch matches the stored value. It then checks whether the full received sequence can be obtained from the re-encoded message by one allowed edit.

\subsection{Organization}
\Cref{sec_preliminary} introduces the notation and terminology. \Cref{sec_sufficondition} outlines the basic idea and establishes sufficient conditions for unique recovery. \Cref{sec_construction} completes the first construction. \Cref{sec_systematiccode} gives the systematic construction. Finally, \Cref{sec_conclusion} concludes the paper.

\section{Preliminaries}\label{sec_preliminary}
A multiset is denoted by double curly braces. For example, for distinct elements
$a$ and $b$, $\multiset{a,a,b}$ denotes the multiset in which $a$ has multiplicity $2$ and $b$ has multiplicity $1$. For an element $x$ and a multiset $A$, we write $m_A(x)$ for the multiplicity of $x$ in $A$, with the convention that $m_A(x)=0$ if $x\notin A$. The cardinality of $A$ is the sum of the multiplicities of its distinct elements. Sums over a multiset count every element with its multiplicity. For multisets $A$ and $B$, their multiset union $A\uplus B$ is defined by $m_{A\uplus B}(x)=m_A(x)+m_B(x)$ for every $x$. For example, $\multiset{a,b,b}\uplus\multiset{a,a,b}=\multiset{a,a,a,b,b,b}$.

Write $[u,v]=\{u,u+1,\ldots,v\}$ for integers $u\le v$. We call $[u,v]$ an \textbf{integer interval}. The size of $[u,v]$ is $v-u+1$. If $v<u$, put $[u,v]=\emptyset$. We also abbreviate $[1,v]$ as $[v]$. For integers $a$ and $b\ge2$, the notation $a\bmod{b}$ denotes the integer $r\in[0,b-1]$ that satisfies $a\equiv r\pmod{b}$. We write $\mathbb{Z}$ for the set of integers. For an integer $m\ge2$, let $\mathbb{Z}_m$ denote the integers modulo $m$, represented by $[0,m-1]$.

For any integer $q\ge2$, let $\Sigma_q=\{0,1,\ldots,q-1\}$ be the $q$-ary alphabet. Let $\Sigma$ be any finite alphabet. For a nonnegative integer $n$, let $\Sigma^n$ be the set of length-$n$ sequences over $\Sigma$. Sequences are written in bold letters, such as $\bmx$ and $\bmX$. The unique length-$0$ sequence is denoted by $\bm\epsilon$. Denote $\Sigma^{*}=\cup_{n\ge0}\Sigma^n$.

For a sequence $\bmx\in\Sigma^n$ with $n\ge1$, the symbol at the $i$-th position is denoted by $x_i$. Therefore, $\bmx$ can also be written as $x_1\cdots x_n$. For two sequences $\bmx\in\Sigma^n$ and $\bmy\in\Sigma^m$, their \textbf{concatenation}, defined as $x_1\cdots x_ny_1\cdots y_m$, is denoted by $\bmx\bmy$. For $a\in\Sigma$ and an integer $r\ge0$, $a^r$ denotes the sequence consisting of $r$ copies of $a$. For $\bmx\in\Sigma^n$ and integers $1\le u\le v\le n$, define $\bmx_{[u,v]}=x_u\cdots x_v$, which is called a \textbf{substring} of $\bmx$. If $v=u-1$, $\bmx_{[u,v]}$ is defined to be $\bm\epsilon$. For $i,j\in[0,n]$, the \textbf{prefix} of length $i$ is $\bmx_{[1,i]}$, and the \textbf{suffix} of length $j$ is $\bmx_{[n-j+1,n]}$.

We write $\abs{\bmx}$ for the length of a sequence $\bmx$. If $S$ is a finite set or multiset, we use $\abs{S}$ to denote its cardinality. If $a$ is a number, we use $\abs{a}$ to denote the absolute value of $a$. The exact meaning of $\abs{\cdot}$ will be clear from the context.

Let $\bmx\in\Sigma^n$ with $n\ge t\ge1$. The sequence $\bmx_{[1,i]}\bmx_{[i+t+1,n]}$ is obtained from $\bmx$ by a $t$-\textbf{burst deletion}, where $i\in[0,n-t]$. For any $\bmx\in\Sigma^n$ with $n\ge0$, the sequence $\bmx_{[1,i]}\bma\bmx_{[i+1,n]}$ is obtained from $\bmx$ by a $t$-\textbf{burst insertion}, where $i\in[0,n]$ and $\bma\in\Sigma^t$. Let $n\ge t$ and $\bmy\in\Sigma^n$. If there exists an interval $I\subseteq[n]$ with $\abs{I}=t$ such that $y_i=x_i$ for every $i\in[n]\setminus I$, we say that $\bmy$ is obtained from $\bmx$ by a $t$-\textbf{burst substitution}.

The $t$-\textbf{burst-deletion ball} centered at $\bmx$ is the set of all sequences obtained from $\bmx$ by a $t$-burst-deletion. The $t$-\textbf{burst-insertion ball} and $t$-\textbf{burst-substitution ball} centered at $\bmx$ are similarly defined. These three balls are respectively denoted by $\cD_t(\bmx)$, $\cI_t(\bmx)$, and $\cS_t(\bmx)$. Define $\cE_t(\bmx)\triangleq\cD_t(\bmx)\cup\cS_t(\bmx)\cup\cI_t(\bmx)$, which is called the $t$-\textbf{burst edit} ball centered at $\bmx$.
\begin{definition}[$t$-burst edit]\label{def_bursteditcode}
For $n> t$, a nonempty subset $\cC\subseteq\Sigma^n$ is called a $t$-\textbf{burst edit correcting code} if $\cE_t(\bmx)\cap\cE_t(\bmx^\prime)=\emptyset$ for any distinct $\bmx,\bmx^\prime\in\cC$.
\end{definition}

The redundancy of a code $\cC\subseteq\Sigma^n$ is defined to be $\rho\parenv{\cC}=\log\parenv{\abs{\Sigma}^n/\abs{\cC}}$, where $\log(\cdot)$ is the base-$2$ logarithm. Since a $t$-burst edit correcting code must correct one substitution, we have the following lower bound.
\begin{proposition}(\cite[Theorem~1.12.1]{HuffmanPless2003})
 Let $\cC\subseteq\Sigma^n$ be a $t$-burst edit correcting code where $n> t$. Then $\rho(\cC)\ge\log\parenv{1+n\parenv{\abs{\Sigma}-1}}$.
\end{proposition}

For fixed $q\ge2$ and $t\ge1$, we seek $q$-ary $t$-burst edit correcting codes in $\Sigma_q^n$ with redundancy $\log n+O_{q,t}(1)$. The three error types give output lengths $n-t$, $n+t$, and $n$, respectively. Thus $\cE_t(\bmx)\cap\cE_t(\bmx^\prime)=\emptyset$ if and only if all three intersections $\cD_t(\bmx)\cap\cD_t(\bmx^\prime)$, $\cI_t(\bmx)\cap\cI_t(\bmx^\prime)$, and $\cS_t(\bmx)\cap\cS_t(\bmx^\prime)$ are empty.
The following proposition further guarantees that it is sufficient to consider only a $t$-burst deletion and a $t$-burst substitution. Schoeny \emph{et al.} prove the result for $q=2$. Their proof also applies to every $q\ge2$.
\begin{proposition}(\cite[Theorem 1]{Schoeny2017IT})\label{prop_reducederror}
For $\bmx,\bmx^\prime \in\Sigma_q^n$ where $n>t$, it holds that $\cD_t(\bmx)\cap\cD_t(\bmx^\prime)=\emptyset$ if and only if $\cI_t(\bmx)\cap\cI_t(\bmx^\prime)=\emptyset$.
\end{proposition}

\section{Sufficient Conditions for Unique Recovery}\label{sec_sufficondition}
Assume $n>t\ge 1$ and $q\ge2$. Let $\cC\subseteq\Sigma_q^n$ be nonempty. By \Cref{def_bursteditcode} and \Cref{prop_reducederror}, to prove that $\cC$ is a $t$-burst edit correcting code, it suffices to prove the following implication: for any $\bmx^{(1)},\bmx^{(2)}\in\cC$, if $\cD_t\parenv{\bmx^{(1)}}\cap\cD_t\parenv{\bmx^{(2)}}\ne\emptyset$ or $\cS_t\parenv{\bmx^{(1)}}\cap\cS_t\parenv{\bmx^{(2)}}\ne\emptyset$, then $\bmx^{(1)}=\bmx^{(2)}$. In this section, we give sufficient conditions for $\bmx^{(1)}=\bmx^{(2)}$. The main result is given in \Cref{prop_goalsummary}.

In \Cref{sec_groupedsequence}, we introduce $t$-grouped sequences and show that $\bmx^{(1)}=\bmx^{(2)}$ if and only if their corresponding $t$-grouped sequences are equal.

\subsection{\texorpdfstring{$t$}{t}-Grouped Sequences}\label{sec_groupedsequence}
For any sequence $\bms=s_1\cdots s_d\in\Sigma_q^d$, define its \textbf{base-$q$ value} by $\val_q(\bms)\triangleq\sum_{h=1}^d s_hq^{d-h}$, with the convention $\val_q(\bm\epsilon)=0$. For integers $q\ge2$, $t\ge1$, and $v\ge1$, put
\begin{equation}\label{eq_QN}
  Q=q^t,\;N_v=\ceilenv{v/t},
\end{equation}
and $r=tN_v-v\in[0,t-1]$. Represent the sequence $\bmz=z_1\cdots z_v\in\Sigma_q^v$ by a $t\times N_v$ array $A(\bmz)=(a_{i,j})$ as follows. Fill each column from top to bottom and the columns from left to right. Complete the last column with $r$ zeros. Specifically, for $i\in[t]$ and $j\in[N_v]$, set $a_{i,j}=z_{(j-1)t+i}$ if $(j-1)t+i\le v$, and $a_{i,j}=0$ otherwise.

For each $j\in[N_v]$, define $Z_j=\val_q(a_{1,j}\cdots a_{t,j})$. Then $Z_j\in\Sigma_Q$. Set $\bmZ=Z_1\cdots Z_{N_v}$. Then $\bmZ\in\Sigma_Q^{N_v}$.
\begin{definition}[$t$-grouped sequence]
 Let $\bmz$ and $\bmZ$ be as above. We call $\bmZ$ the \textbf{$t$-grouped sequence} corresponding to $\bmz$. Each $Z_j$ is called a \textbf{grouped symbol}.
\end{definition}
For $i\in[t]$ and $j\in[N_v]$ with $(j-1)t+i\le v$, we have $z_{(j-1)t+i}=\floorenv{Z_j/q^{t-i}}\bmod q$. Hence the following observation holds.
\begin{observation}\label{obs_Ztoz}
    The pair $(v,\bmZ)$ determines the original $\bmz$.
\end{observation}
\begin{example}
Let $q=3$, $t=2$, $v=5$, and $\bmz=10212$. Then $Q=9$, $N_v=3$, and $r=2\cdot3-5=1$. By definition, we have
\[
 A(\bmz)=\begin{pmatrix}1&2&2\\0&1&0\end{pmatrix},
 \;\bmZ=376,
\]
where $Z_1=1\cdot3+0=3$, $Z_2=2\cdot3+1=7$, and $Z_3=2\cdot3+0=6$. Conversely, writing $3,7,6$ as sequences in $\Sigma_3^2$ gives $102120$. Removing its final zero recovers the original $\bmz$. Deleting positions $2$ and $3$ from $\bmz$ gives $\bmz^\prime=112$. By definition, we have
$$
A(\bmz^\prime)=
\begin{pmatrix}
  1&2\\
  1&0
\end{pmatrix},\;
\bmZ^\prime=46.
$$
\end{example}

Return to the sequences $\bmx^{(1)}$ and $\bmx^{(2)}$ considered at the beginning of this section. Let $\bmX^{(1)}$ and $\bmX^{(2)}$ be their respective $t$-grouped sequences. By \Cref{obs_Ztoz}, it suffices to prove $\bmX^{(1)}=\bmX^{(2)}$. The next subsection gives sufficient conditions that imply this equality.

\subsection{Accumulative Differential Sequence and Its Complement}
Let $Q$ be as in \eqref{eq_QN}. For $a,b\in\Sigma_Q$, define $a\ominus b=(a-b)\bmod Q$. For a sequence $\bmZ=Z_1\cdots Z_N\in\Sigma_Q^N$ with $N\ge1$, put $Z_0=Z_{N+1}=0$. Define
\begin{equation}\label{eq_defg}
 g_0(\bmZ)=0,\;
 g_i(\bmZ)=\sum_{h=1}^i\bigl(Z_h\ominus Z_{h-1}\bigr),
\end{equation}
for every $i\in[N+1]$. The sum defining $g_i(\bmZ)$ is an ordinary integer sum. The sequence $g_1(\bmZ)\cdots g_N(\bmZ)$ is the \textbf{accumulative differential sequence} as defined in~\cite[Definition 16]{SunGepartition2026IT}.
It follows immediately from \eqref{eq_defg} that
\begin{equation}\label{eq_defgbasic}
\begin{gathered}
 0\le g_{i+1}(\bmZ)-g_i(\bmZ)\le Q-1,\;(0\le i\le N),\\
 g_i(\bmZ)\equiv Z_i\pmod Q,\;(0\le i\le N+1).
\end{gathered}
\end{equation}

For every $i\in[0,N+1]$, define
\begin{equation}\label{eq_defh}
    h_i(\bmZ)=Qi-g_i(\bmZ).
\end{equation}
By \eqref{eq_defgbasic}, we have
\begin{equation}\label{eq_hincreament}
 1\le h_{i+1}(\bmZ)-h_i(\bmZ)\le Q
\end{equation}
for every $i\in[0,N]$ and
\begin{equation}\label{eq_htoZ}
    h_i(\bmZ)\equiv-Z_i\pmod Q
\end{equation}
for every $i\in[0,N+1]$.

Define $\cM_g(\bmZ)\triangleq\multiset{g_1(\bmZ),\ldots,g_N(\bmZ)}$ and $\cM_h(\bmZ)\triangleq\multiset{h_1(\bmZ),\ldots,h_N(\bmZ)}$.
\begin{lemma}\label{lem_multisettoZ}
    Either of the two multisets $\cM_g(\bmZ)$ and $\cM_h(\bmZ)$ uniquely determines $\bmZ$.
\end{lemma}
\begin{IEEEproof}
    By \eqref{eq_defgbasic}, we have $g_1(\bmZ)\le\cdots\le g_N(\bmZ)$. Therefore, the multiset $\cM_g(\bmZ)$ uniquely determines the tuple $\parenv{g_1(\bmZ),\ldots,g_N(\bmZ)}$. Then \eqref{eq_defgbasic} gives $Z_i=g_i(\bmZ)\bmod Q$ for every $i\in[N]$. The claim for $\cM_h(\bmZ)$ follows similarly from \eqref{eq_hincreament} and \eqref{eq_htoZ}.
\end{IEEEproof}

By this lemma, the equality $\bmX^{(1)}=\bmX^{(2)}$ follows from either $\cM_g\parenv{\bmX^{(1)}}=\cM_g\parenv{\bmX^{(2)}}$ or $\cM_h\parenv{\bmX^{(1)}}=\cM_h\parenv{\bmX^{(2)}}$. We next compare these multisets using the local differences between $\bmX^{(1)}$ and $\bmX^{(2)}$.

\subsection{Local Changes and Multiset Comparisons}
We first study how a $t$-burst-deletion or a $t$-burst-substitution in $\bmx$ affects its $t$-grouped sequence $\bmX$.
\begin{lemma}\label{lem_inducederror}
For integers $q\ge2$ and $n> t\ge1$, let $\bmx\in\Sigma_q^n$ and $\bmy\in\cD_t(\bmx)\cup\cS_t(\bmx)$. Let $\bmX$ and $\bmY$ be the $t$-grouped sequences of $\bmx$ and $\bmy$, respectively.
\begin{enumerate}[label=(\roman*), ref=(\roman*)]
  \item If $\bmy\in\cD_t(\bmx)$, then $\bmY$ is obtained from $\bmX$ by deleting one symbol or by replacing two adjacent symbols by one symbol.
  \item If $\bmy\in\cS_t(\bmx)$, then $\bmY\in\cS_2(\bmX)$.
\end{enumerate}
Let $N=\abs{\bmY}$ and
\begin{equation}\label{eq_ell}
  \ell=
  \begin{cases}
  1,&\bmy\in\cD_t(\bmx),\\
  2,&\bmy\in\cS_t(\bmx).
  \end{cases}
\end{equation}
There are $a_1,a_2\in\Sigma_Q$ and an integer $i\in[0,N-\ell]$ such that
\begin{equation}\label{eq_reconstruction}
 \bmX=\bmY_{[1,i]}a_1a_2\bmY_{[i+\ell+1,N]}.
\end{equation}
\end{lemma}
\begin{IEEEproof}
In this proof, set $x_j=0$ for every $n<j\le t\ceilenv{n/t}$. For $1\le u\le v\le t\ceilenv{n/t}$, write
$\bmx_{[u,v]}=x_u\cdots x_v$. Since $n>t$, we have $\abs{\bmX}\ge2$. Thus, it holds that $\abs{\bmY}=\abs{\bmX}-1\ge1$ when $\bmy\in\cD_t(\bmx)$.

(i) Suppose $\bmy\in\cD_t(\bmx)$. Then there exists an integer $p\in[0,n-t]$ such that $\bmy=\bmx_{[1,p]}\bmx_{[p+t+1,n]}$. Let $\bms=\bmx_{[p+1,p+t]}$ be the deleted substring.
Let $p_0=p\bmod t$.

If $p_0=0$, then $\bms$ forms the $(p/t+1)$-th column of $A(\bmx)$. Consequently, $A(\bmy)$ is obtained from $A(\bmx)$ by deleting the $(p/t+1)$-th column. This implies that $\bmY$ is obtained from $\bmX$ by deleting $X_{p/t+1}$. If $p=0$, take $i=0$, $a_1=X_1$, and $a_2=Y_1$. If $p>0$, take $i=p/t-1$, $a_1=Y_{p/t}$, and $a_2=X_{p/t+1}$. In both cases $i\in[0,N-1]$, and \eqref{eq_reconstruction} holds.

Now suppose $p_0>0$. Write $\bms=\bms_1\bms_2$, where $\bms_1$ is the length-$(t-p_0)$ suffix of the $\ceilenv{p/t}$-th column of $A(\bmx)$ and $\bms_2$ is the length-$p_0$ prefix of the $\parenv{\ceilenv{p/t}+1}$-th column of $A(\bmx)$. These two columns are $\bm\alpha\bms_1$ and $\bms_2\bm\beta$, where $\bm\alpha=\bmx_{[p-p_0+1,p]}$ and $\bm\beta=\bmx_{[p+t+1,p+2t-p_0]}$. They are replaced by the $\ceilenv{p/t}$-th column $\bm\alpha\bm\beta$ of $A(\bmy)$. As a result, $\bmY$ is obtained from $\bmX$ by replacing $X_{\ceilenv{p/t}}X_{\ceilenv{p/t}+1}$ with $Y_{\ceilenv{p/t}}$. Let $i=\ceilenv{p/t}-1$, $a_1=X_{\ceilenv{p/t}}$ and $a_2=X_{\ceilenv{p/t}+1}$. Then \eqref{eq_reconstruction} holds.

(ii) Suppose $\bmy\in\cS_t(\bmx)$. If $\bmy=\bmx$, then $\bmY=\bmX$. Thus the inclusion $\bmY\in\cS_2(\bmX)$ and \eqref{eq_reconstruction} trivially hold. If $\bmy\ne\bmx$, let $I=\{j\in[n]:x_j\ne y_j\}$. Then $I\ne\emptyset$. Let $p_1=\min I$, $p_2=\max I$. Since $\bmy\in\cS_t(\bmx)$, we have $p_2-p_1+1\le t$. Let $p=\min\{p_1,n-t+1\}$. Then we have
$1\le p\le p_1\le p_2\le p+t-1\le n$. Moreover, $x_i=y_i$ for every $i\in[n]\setminus[p,p+t-1]$.
Put $\bms=\bmx_{[p,p+t-1]}$, $\bms'=\bmy_{[p,p+t-1]}$. Then $\bms\ne\bms^\prime$, since $\bmx\ne\bmy$.

Let $p_0=(p-1)\bmod t$. If $p_0=0$, then $A(\bmy)$ is obtained from $A(\bmx)$ by substituting the $\ceilenv{p/t}$-th column, implying that $\bmY$ is obtained from $\bmX$ by replacing $X_{\ceilenv{p/t}}$ with $Y_{\ceilenv{p/t}}$. Hence, $\bmY\in\cS_2(\bmX)$. Let $i=\ceilenv{p/t}-1$ if $\ceilenv{p/t}<N$ and $i=\ceilenv{p/t}-2$ if $\ceilenv{p/t}=N$. Let $a_1=X_{i+1}$ and $a_2=X_{i+2}$. Then $i\in[0,N-2]$, and \eqref{eq_reconstruction} holds.

Now assume $p_0>0$. Write $\bms=\bms_1\bms_2$, where $\bms_1$ is the length-$(t-p_0)$ suffix of the $\ceilenv{p/t}$-th column of $A(\bmx)$ and $\bms_2$ is the length-$p_0$ prefix of the $\parenv{\ceilenv{p/t}+1}$-th column of $A(\bmx)$. These two columns are $\bm\alpha\bms_1$ and $\bms_2\bm\beta$, where $\bm\alpha=\bmx_{[p-p_0,p-1]}$ and $\bm\beta=\bmx_{[p+t,p+2t-p_0-1]}$. We can also write $\bms^\prime=\bms_1^\prime\bms_2^\prime$, where $\bms_1^\prime$ is the length-$(t-p_0)$ suffix of the $\ceilenv{p/t}$-th column of $A(\bmy)$ and $\bms_2^\prime$ is the length-$p_0$ prefix of the $\parenv{\ceilenv{p/t}+1}$-th column of $A(\bmy)$. These two columns are $\bm\alpha\bms_1^\prime$ and $\bms_2^\prime\bm\beta$. Since $A(\bmy)$ is obtained from $A(\bmx)$ by substituting the $\ceilenv{p/t}$-th and the $\parenv{\ceilenv{p/t}+1}$-th columns of $A(\bmx)$, we conclude that $\bmY$ is obtained from $\bmX$ by replacing $X_{\ceilenv{p/t}}X_{\ceilenv{p/t}+1}$ with $Y_{\ceilenv{p/t}}Y_{\ceilenv{p/t}+1}$. Therefore, $\bmY\in\cS_2(\bmX)$. Let $i=\ceilenv{p/t}-1$, $a_1=X_{\ceilenv{p/t}}$ and $a_2=X_{\ceilenv{p/t}+1}$. Then we obtain \eqref{eq_reconstruction}.
\end{IEEEproof}

Next, we study the information about $\cM_g\parenv{\bmX}$ that can be obtained from $\bmY$.
\begin{lemma}\label{lem_gN}
Let $\bmY\in\Sigma_Q^N$ with $N\ge1$, and let $\ell,i$ be integers satisfying $\ell\in\{1,2\}$ and $i\in[0,N-\ell]$. For $a_1 a_{2}\in\Sigma_Q^{2}$, define $\bmX=\bmY_{[1,i]}a_1a_2\bmY_{[i+\ell+1,N]}$. In other words, $\bmX$ is obtained from $\bmY$ by replacing $\bmY_{[i+1,i+\ell]}$ with $a_1a_2$.
\begin{enumerate}[label=(\roman*), ref=(\roman*)]
  \item There is an integer $\kappa$ with $|\kappa|\le2$ such that
      \begin{equation}\label{eq_deltagN}
      g_{\abs{\bmX}+1}(\bmX)-g_{N+1}(\bmY)=\kappa Q.
      \end{equation}
  \item If $\frac{g_{\abs{\bmX}+1}(\bmX)}{Q}\bmod{5}$ is given, the exact value of $\kappa$ in part (i) can be determined from $\bmY$.
\end{enumerate}
\end{lemma}
\begin{IEEEproof}
(i) Put $u=Y_i$ and $v=Y_{i+\ell+1}$, where $Y_0=Y_{N+1}=0$. Set $a_0=b_0=u$, $a_{3}=b_{\ell+1}=v$, and $b_h=Y_{i+h}$ for $h\in[\ell]$.

Define $\lambda_j=\sum_{h=1}^j(a_h\ominus a_{h-1})$ for $j\in[3]$ and $\lambda^{\prime}_j=\sum_{h=1}^j(b_h\ominus b_{h-1})$ for $j\in[\ell+1]$. Let $\kappa=\frac{\lambda_{3}-\lambda_{\ell+1}^\prime}{Q}$. Since $\ell+1\le3$, we have $\lambda_{3},\lambda_{\ell+1}^\prime\in [0,3(Q-1)]$. Then it follows that $\abs{\kappa}\le\frac{3(Q-1)}Q<3$.

Put $e=2-\ell$. Then $|\bmX|=N+e$. By \eqref{eq_defg} and the definition of $\bmX$, we have
\begin{equation}\label{eq_twog1}
\begin{aligned}
   X_j&=Y_j,\;\forall j\in[0,i],\\
   X_{j+e}&=Y_j,\;\forall j\in[i+\ell+1,N+1],\\
    g_j(\bmX)&=g_j(\bmY),\;\forall j\in[0,i],\\
    g_{i+j}(\bmX)&=g_i(\bmY)+\lambda_j,\;\forall j\in[3],
\end{aligned}
\end{equation}
and
\begin{align}
 g_{j+e}(\bmX)
 &=g_i(\bmY)+\lambda_{3}
   +\sum_{r=i+\ell+2}^{j}(Y_r\ominus Y_{r-1}),\label{eq_twog2}\\
 g_j(\bmY)
 &=g_i(\bmY)+\lambda_{\ell+1}^\prime
   +\sum_{r=i+\ell+2}^{j}(Y_r\ominus Y_{r-1}).\label{eq_twog3}
\end{align}
for every  $j\in[i+\ell+1,N+1]$. Subtracting \eqref{eq_twog3} from \eqref{eq_twog2} gives
\begin{equation}\label{eq_twog4}
    g_{j+e}(\bmX)=g_j(\bmY)+Q\kappa
\end{equation}
for every $j\in[i+\ell+1,N+1]$. Taking $j=N+1$ yields
$g_{\abs{\bmX}+1}(\bmX)-g_{N+1}(\bmY)=Q\kappa$. Since $g_{\abs{\bmX}+1}(\bmX)\equiv g_{N+1}(\bmY)\equiv 0\pmod{Q}$ by \eqref{eq_defgbasic}, we conclude that $\kappa\in\mathbb{Z}$ and therefore, $\abs{\kappa}\le 2$.

(ii) By part (i), the integer $\kappa=\frac{g_{\abs{\bmX}+1}(\bmX)-g_{N+1}(\bmY)}{Q}$ lies in $[-2,2]$. The given value $\frac{g_{\abs{\bmX}+1}(\bmX)}{Q}\bmod{5}$ allows us to compute $\kappa\bmod{5}=\parenv{\frac{g_{\abs{\bmX}+1}(\bmX)}{Q}-\frac{g_{N+1}(\bmY)}{Q}}\bmod{5}$. This uniquely determines $\kappa$.
\end{IEEEproof}

Let $\bmY\in\Sigma_Q^N$ where $N\ge1$. For $r\in\{1,2\}$, let $\bmX^{(r)}=\bmY_{[1,i_r]}a_1^{(r)}a_2^{(r)}\bmY_{[i_r+\ell+1,N]}$, where $\ell\in\{1,2\}$, $i_r\in[0,N-\ell]$ and $a_1^{(r)},a_2^{(r)}\in\Sigma_Q$.
Recall that $\cM_g(\bmZ)=\multiset{g_1(\bmZ),\ldots,g_{\abs{\bmZ}}(\bmZ)}$ and $\cM_h(\bmZ)=\multiset{h_1(\bmZ),\ldots,h_{\abs{\bmZ}}(\bmZ)}$ for any nonempty $\bmZ\in\Sigma_Q^{*}$. The next lemma compares $\cM_g\parenv{\bmX^{(1)}}$ with $\cM_g\parenv{\bmX^{(2)}}$, and $\cM_h\parenv{\bmX^{(1)}}$ with $\cM_h\parenv{\bmX^{(2)}}$.

\begin{lemma}\label{lem_multisetgh}
Let $\bmX^{(1)}$, $\bmX^{(2)}$, $\bmY$, $N$, $i_1$, $i_2$, and $\ell$ be as above. Assume $i_1\le i_2$. Denote $e=2-\ell$. Suppose $\frac{g_{N+e+1}\parenv{\bmX^{(1)}}}{Q}\equiv\frac{g_{N+e+1}\parenv{\bmX^{(2)}}}{Q}\pmod{5}$. Let $\kappa=\frac{g_{N+e+1}\parenv{\bmX^{(1)}}-g_{N+1}(\bmY)}{Q}$. For $r\in[2]$ and $\psi\in\{g,h\}$, define
\begin{equation}\label{eq_ArBr}
 \cA_r^\psi=\multiset{\psi_{i_r+u}\parenv{\bmX^{(r)}}:u\in[2]},
 \;
 \cB_r^\psi=\multiset{\psi_{i_r+u}(\bmY):u\in[\ell]}.
\end{equation}
  \begin{enumerate}[label=(\roman*), ref=(\roman*)]
    \item Let $I=\sparenv{i_1+1,i_2+2}$. Then $g_u\parenv{\bmX^{(1)}}=g_u\parenv{\bmX^{(2)}}$ for every $u\in[N+e]\setminus I$.
    \item If $\kappa=0$, then $\cM_g\parenv{\bmX^{(r)}}\uplus\cB_r^g=\cM_g(\bmY)\uplus\cA_r^g$ for each $r\in\{1,2\}$. Moreover, if $\cA_1^g\uplus\cB_2^g=\cA_2^g\uplus\cB_1^g$, then $\bmX^{(1)}=\bmX^{(2)}$.
    \item If $\kappa=\ell=1$, then $\cM_h\parenv{\bmX^{(r)}}\uplus\cB_r^h=\cM_h(\bmY)\uplus\cA_r^h$ for each $r\in\{1,2\}$. Moreover, if $\cA_1^h\uplus\cB_2^h=\cA_2^h\uplus\cB_1^h$, then $\bmX^{(1)}=\bmX^{(2)}$.
  \end{enumerate}
\end{lemma}
\begin{IEEEproof}
It is clear that $\abs{\bmX^{(1)}}=\abs{\bmX^{(2)}}=N+e$. Since $\frac{g_{N+e+1}\parenv{\bmX^{(1)}}}{Q}\equiv\frac{g_{N+e+1}\parenv{\bmX^{(2)}}}{Q}\pmod{5}$, it follows from \Cref{lem_gN}~(ii) that $\frac{g_{N+e+1}\parenv{\bmX^{(1)}}}{Q}=\frac{g_{N+e+1}\parenv{\bmX^{(2)}}}{Q}$. Therefore, we have $\kappa=\frac{g_{N+e+1}\parenv{\bmX^{(2)}}-g_{N+1}(\bmY)}{Q}$.

(i) Since $i_2\le N-\ell$, we have $i_2+2\le N+e$, which implies $I\subseteq[N+e]$. For every $u\in[0,i_1]$, the third line of
\eqref{eq_twog1} gives $g_u\parenv{\bmX^{(1)}}=g_u(\bmY)
 =g_u\parenv{\bmX^{(2)}}$. For every $u\in[i_2+3,N+e]$, we have
$u-e\in[i_2+\ell+1,N]\subseteq[i_r+\ell+1,N]$
for both $r\in[2]$. Then it follows from \eqref{eq_twog4} that $g_u\parenv{\bmX^{(1)}}=g_{u-e}(\bmY)+Q\kappa=g_u\parenv{\bmX^{(2)}}$.
Thus, $g_u\parenv{\bmX^{(1)}}=g_u\parenv{\bmX^{(2)}}$ for every $u\in[N+e]\setminus I$.

(ii) In this case, it follows from \eqref{eq_twog4} that $g_{u+e}\parenv{\bmX^{(r)}}=g_u(\bmY)$ for every $u\in[i_r+\ell+1,N+1]$ and $r\in[2]$. Combining this with the third line of \eqref{eq_twog1} gives
$\cM_g\parenv{\bmX^{(r)}}\uplus\cB_r^g
 =\cM_g(\bmY)\uplus\cA_r^g$ for each $r\in[2]$. If $\cA_1^g\uplus\cB_2^g=\cA_2^g\uplus\cB_1^g$, then $\cM_g\parenv{\bmX^{(1)}}\uplus\cB_1^g\uplus\cB_2^g=\cM_g(\bmY)\uplus\cA_1^g\uplus\cB_2^g=\cM_g(\bmY)\uplus\cA_2^g\uplus\cB_1^g=\cM_g\parenv{\bmX^{(2)}}\uplus\cB_2^g\uplus\cB_1^g$.
This implies $\cM_g\parenv{\bmX^{(1)}}=\cM_g\parenv{\bmX^{(2)}}$. Then by \Cref{lem_multisettoZ} and \Cref{obs_Ztoz}, we have $\bmX^{(1)}=\bmX^{(2)}$.

(iii) In this case, $e=\ell=1$. For $r\in[2]$ and $u\in[i_r+\ell+1,N]$, equations \eqref{eq_defh} and \eqref{eq_twog4} yield
\begin{equation}\label{eq_h1}
 h_{u+e}\parenv{\bmX^{(r)}}=h_u(\bmY).
\end{equation}
The third line of \eqref{eq_twog1}, together with \eqref{eq_defh}, gives
\begin{equation}\label{eq_h2}
    h_u\parenv{\bmX^{(r)}}=h_u(\bmY)
\end{equation}
for every $u\in[0,i_r]$ and $r\in[2]$. Combining \eqref{eq_h1} and \eqref{eq_h2}, we obtain $\cM_h\parenv{\bmX^{(r)}}\uplus\cB_r^h=\cM_h(\bmY)\uplus\cA_r^h$. If $\cA_1^h\uplus\cB_2^h=\cA_2^h\uplus\cB_1^h$, then
$\cM_h\parenv{\bmX^{(1)}}\uplus\cB_1^h\uplus\cB_2^h=\cM_h(\bmY)\uplus\cA_1^h\uplus\cB_2^h=\cM_h(\bmY)\uplus\cA_2^h\uplus\cB_1^h=\cM_h\parenv{\bmX^{(2)}}\uplus\cB_2^h\uplus\cB_1^h$.
Therefore, $\cM_h\parenv{\bmX^{(1)}}=\cM_h\parenv{\bmX^{(2)}}$. By \Cref{lem_multisettoZ} and \Cref{obs_Ztoz}, this gives $\bmX^{(1)}=\bmX^{(2)}$.
\end{IEEEproof}

\subsection{Sufficient Conditions for Unique Recovery}
Recall that $\cD_t\parenv{\bmx^{(1)}}\cap\cD_t\parenv{\bmx^{(2)}}\ne\emptyset$ or $\cS_t\parenv{\bmx^{(1)}}\cap\cS_t\parenv{\bmx^{(2)}}\ne\emptyset$. Let $\bmy\in\parenv{\cD_t\parenv{\bmx^{(1)}}\cap\cD_t\parenv{\bmx^{(2)}}}\cup\parenv{\cS_t\parenv{\bmx^{(1)}}\cap\cS_t\parenv{\bmx^{(2)}}}$ and $\bmY\in\Sigma_Q^N$ be the $t$-grouped sequence of $\bmy$. For $r\in\{1,2\}$, let $\bmX^{(r)}$ be the $t$-grouped sequence of $\bmx^{(r)}$. By \Cref{lem_inducederror}, both $\bmX^{(1)}$ and $\bmX^{(2)}$ have the form used in \Cref{lem_multisetgh}, with a common $\ell$ given by \eqref{eq_ell}. Relabel them if necessary so that $i_1\le i_2$. Put $e=2-\ell$. Assume that $\frac{g_{N+e+1}\parenv{\bmX^{(1)}}}{Q}\equiv\frac{g_{N+e+1}\parenv{\bmX^{(2)}}}{Q}\pmod{5}$.
Use $\kappa$, $\cA_r^\psi$, and $\cB_r^\psi$ from \Cref{lem_multisetgh}, and put $I=[i_1+1,i_2+2]$.
Then \Cref{lem_multisetgh} applies. Together with \Cref{lem_multisettoZ,obs_Ztoz}, it shows that $\bmx^{(1)}=\bmx^{(2)}$ follows from any one of the following properties:
\begin{enumerate}[label=\textup{(P\arabic*)}, ref=\textup{(P\arabic*)}]
  \item $\multiset{g_u\parenv{\bmX^{(1)}}:u\in I}=\multiset{g_u\parenv{\bmX^{(2)}}:u\in I}$;\label{P1}
  \item $\cA_1^g\uplus\cB_2^g=\cA_2^g\uplus\cB_1^g$ when $\kappa=0$;\label{P2}
  \item $\cA_1^h\uplus\cB_2^h=\cA_2^h\uplus\cB_1^h$ when $\kappa=\ell=1$.\label{P3}
\end{enumerate}

The conditions above require equality of multisets of integers. The next lemma and corollary show how to obtain these equalities from congruences of power sums.
\begin{lemma}(\cite[Proof of Lemma 4.1]{Lara2010SIAM})\label{lem_powercongruence}
Let $p$ be a prime and $s\in[p-1]$. A multiset $\cA$ of $s$ elements of $\mathbb{Z}_p$ is uniquely determined by the residues
$P_j=\sum_{a\in \cA}a^j\in\mathbb{Z}_p$, $j\in[s]$.
Given these residues and $s$, the multiset $\cA$ can be uniquely recovered in $O(s^2+ps)$ arithmetic operations in $\mathbb{Z}_p$.
\end{lemma}
\begin{IEEEproof}
Let $e_k$ be the $k$-th elementary symmetric function of the elements of $\cA$, counted with multiplicity, and put $e_0=1$.
Newton's identities, as given in \cite[page 23, (2.11$^\prime$)]{Macdonald1995}, state that
$$
 k e_k=\sum_{j=1}^k(-1)^{j-1}e_{k-j}P_j
$$
for every $k\in[s]$. These polynomial identities over the integers also hold in $\mathbb{Z}_p$.
Since $1\le s<p$, each $k\in[s]$ is invertible in $\mathbb{Z}_p$.
This recurrence computes $e_1,\ldots,e_s$ uniquely using $O(s^2)$ field operations.
These values determine the monic polynomial
$f(x)=x^s-e_1x^{s-1}+\cdots+(-1)^s e_s
=\prod_{a\in\cA}(x-a)$ in $\mathbb{Z}_p[x]$.
The roots of $f$, counted with multiplicity, form exactly $\cA$. For a direct algorithm, set $\widetilde{f}(x)=f(x)$. For each $c\in\mathbb{Z}_p$, while $\widetilde{f}(c)=0$,
replace $\widetilde{f}(x)$ by $\widetilde{f}(x)/(x-c)$. The number of divisions for each $c$ is its multiplicity in $\cA$. The evaluations use $O(ps)$ operations. There are at most $s$ divisions. These divisions and their associated tests use $O(s^2)$ operations. This completes the proof.
\end{IEEEproof}

\begin{corollary}\label{cor_powersum}
Let $p$ be prime and $s\in[p-1]$. Let $a\le b$ be integers satisfying $b-a<p$. Suppose that $\cA$ and $\cB$ are multisets, each consisting of $s$ elements from $[a,b]$. If
\begin{equation}\label{eq_powercongruence1}
 \sum_{z\in\cA}z^j\equiv\sum_{z\in\cB}z^j\pmod{p}
\end{equation}
for every $j\in[s]$, then $\cA=\cB$ as multisets of integers.
\end{corollary}
\begin{IEEEproof}
It follows from \Cref{lem_powercongruence} and \eqref{eq_powercongruence1} that $\multiset{z\bmod{p}:z\in\cA}=\multiset{z\bmod{p}:z\in\cB}$. Since all elements in $\cA$ and $\cB$ belong to $[a,b]$ and $b-a<p$, we can therefore conclude that $\cA=\cB$.
\end{IEEEproof}

This corollary and the discussion at the beginning of this subsection give the following result. It guides our construction in the next section.
\begin{proposition}\label{prop_goalsummary}
  Use the notation and assumptions from the beginning of this subsection. Suppose that there is a prime $p$ such that at least one of the following conditions holds.
  \begin{enumerate}[label=\textup{(P\arabic*')}, ref=\textup{(P\arabic*')}]
    \item\label{P1'} The indices $i_1,i_2$ satisfy $(i_2-i_1+2)(Q-1)<p$. The congruence 
    \begin{equation}\label{eq_localmod1}
        \sum_{u\in I}g_u(\bmX^{(1)})^j\equiv\sum_{u\in I}g_u(\bmX^{(2)})^j\pmod{p}
    \end{equation}
    holds for every $j\in\sparenv{|I|}$.
    \item\label{P2'} The parameters satisfy $\kappa=0$ and $2+\ell<p$. The indices $i_1$ and $i_2$ satisfy $g_{i_2}(\bmY)-g_{i_1}(\bmY)<p-2(Q-1)$. The congruence
    \begin{equation}\label{eq_localmod2}
        \sum_{z\in \cA_1^g\uplus\cB_2^g}z^j\equiv\sum_{z\in\cA_2^g\uplus\cB_1^g}z^j\pmod{p}
    \end{equation}
    holds for every $j\in[2+\ell]$.
    \item\label{P3'} The parameters satisfy $\kappa=\ell=1$ and $3<p$. The indices $i_1$ and $i_2$ satisfy $h_{i_2}(\bmY)-h_{i_1}(\bmY)<p-2Q$. The congruence
    \begin{equation}\label{eq_localmod3}
        \sum_{z\in \cA_1^h\uplus\cB_2^h}z^j\equiv\sum_{z\in\cA_2^h\uplus\cB_1^h}z^j\pmod{p}
    \end{equation}
    holds for every $j\in[3]$.
  \end{enumerate}
  Then $\bmx^{(1)}=\bmx^{(2)}$.
\end{proposition}
\begin{IEEEproof}
First, suppose that \ref{P1'} holds. We prove that property \ref{P1} holds. Let $s=i_2-i_1+2=\abs{I}$. By assumption, we have $s<p/(Q-1)\le p$. The first line of \eqref{eq_defgbasic} gives $0\le g_u\parenv{\bmX^{(r)}}-g_{i_1}(\bmY)
 \le(u-i_1)(Q-1)\le s(Q-1)$
for every $u\in I$. Consequently,
$g_u\parenv{\bmX^{(r)}}\in[g_{i_1}(\bmY),g_{i_1}(\bmY)+s(Q-1)]$ for every $r\in[2]$ and $u\in I$. The integer interval $[g_{i_1}(\bmY),g_{i_1}(\bmY)+s(Q-1)]$ has size $s(Q-1)+1\le p$. Now it follows from \eqref{eq_localmod1} and \Cref{cor_powersum} that $\multiset{g_u\parenv{\bmX^{(1)}}:u\in I}=\multiset{g_u\parenv{\bmX^{(2)}}:u\in I}$.

Next, suppose that \ref{P2'} holds. We prove that \ref{P2} holds. First, we have $\abs{\cA_1^g\uplus\cB_2^g}=\abs{\cA_2^g\uplus\cB_1^g}=2+\ell<p$. By~\eqref{eq_twog1}, \eqref{eq_defgbasic} and \eqref{eq_ArBr}, the elements in either $\cA_1^g\uplus\cB_2^g$ or $\cA_2^g\uplus\cB_1^g$ belong to
$[g_{i_1}(\bmY),g_{i_2}(\bmY)+2(Q-1)]$, which has size $g_{i_2}(\bmY)-g_{i_1}(\bmY)+2(Q-1)+1\le p$ by assumption. Now it follows from \eqref{eq_localmod2} and \Cref{cor_powersum} that $\cA_1^g\uplus\cB_2^g=\cA_2^g\uplus\cB_1^g$.

Finally, suppose that \ref{P3'} holds. We prove that \ref{P3} holds. First, notice that $\abs{\cA_1^h\uplus\cB_2^h}=\abs{\cA_2^h\uplus\cB_1^h}=2+\ell=3<p$.
By~\eqref{eq_hincreament}, \eqref{eq_h2} and \eqref{eq_ArBr}, the elements in either $\cA_1^h\uplus\cB_2^h$ or $\cA_2^h\uplus\cB_1^h$ belong to
$[h_{i_1}(\bmY),h_{i_2}(\bmY)+2Q]$, which has size $h_{i_2}(\bmY)-h_{i_1}(\bmY)+2Q+1\le p$ by assumption. Now it follows from \eqref{eq_localmod3} and \Cref{cor_powersum} that $\cA_1^h\uplus\cB_2^h=\cA_2^h\uplus\cB_1^h$.
\end{IEEEproof}

\section{The Code Construction}\label{sec_construction}
In this section, we construct a sketch $\mathsf{S}_n$ on $\Sigma_q^n$ with the property: whenever $\cE_t\parenv{\bmx^{(1)}}\cap\cE_t\parenv{\bmx^{(2)}}\ne\emptyset$ and $\mathsf{S}_n\parenv{\bmx^{(1)}}=\mathsf{S}_n\parenv{\bmx^{(2)}}$, at least one of \ref{P1'}, \ref{P2'} and \ref{P3'} in \Cref{prop_goalsummary} holds. Hence, this sketch gives a $t$-burst edit correcting code, which is presented in \Cref{cor_thecode}.

Recall from \eqref{eq_QN} that $Q=q^t$. In the remainder of this paper, put
\begin{equation}\label{eq_WandU}
    W=2Q(Q-1)+1,\;U=W+Q-1=Q(2Q-1).
\end{equation}
For every $a\in\Sigma_Q$, define its \textbf{weight} by $w(a)\triangleq W+a$. Clearly, $W\le w(a)\le U$. For a sequence $\bmZ\in\Sigma_Q^N$, define $\lwt{\bmZ}\triangleq\sum_{i=1}^N Z_i$. For any two sequences $\bmX,\bmY\in\Sigma_Q^{*}$, define
\begin{equation}\label{eq_deltaDelta}
    \begin{aligned}
        \delta_{\bmX,\bmY}=\lwt{\bmX}-\lwt{\bmY},\\
        D_{\bmX,\bmY}=\sum_{i=1}^{|\bmX|}w(X_i)-\sum_{i=1}^{\abs{\bmY}}w(Y_i).
    \end{aligned}
\end{equation}

\begin{lemma}\label{lem_deltaD}
Suppose that $\bmx\in\Sigma_q^n$, where $n> t$. Let $\bmy\in\cD_t(\bmx)\cup\cS_t(\bmx)$. Let $\bmX,\bmY$ be the $t$-grouped sequences corresponding to $\bmx$ and $\bmy$, respectively.
\begin{enumerate}[label=(\roman*), ref=(\roman*)]
    \item If $\bmy\in\cD_t(\bmx)$, then $0\le\delta_{\bmX,\bmY}\le Q-1$ and $D_{\bmX,\bmY}=W+\delta_{\bmX,\bmY}\in[W,U]$.
    \item If $\bmy\in\cS_t(\bmx)$, then $\abs{\delta_{\bmX,\bmY}}\le Q-1$ and $D_{\bmX,\bmY}=\delta_{\bmX,\bmY}$. Moreover, $D_{\bmX,\bmY}=0$ if and only if $\bmx=\bmy$.
\end{enumerate}
\end{lemma}
\begin{IEEEproof}
The identity $w(a)=W+a$ gives $D_{\bmX,\bmY}=W\parenv{|\bmX|-\abs{\bmY}}+\delta_{\bmX,\bmY}$. In the remainder of this proof, we use the notation from the proof of \Cref{lem_inducederror}.

(i) Suppose $\bmy\in\cD_t(\bmx)$. If $p_0=0$, then $A(\bmy)$ is obtained from $A(\bmx)$ by deleting the $(p/t+1)$-th column, which is $\bms$. Therefore, we have $\delta_{\bmX,\bmY}=\val_q(\bms)\in[0,Q-1]$. If $p_0>0$, the two adjacent columns $\bm\alpha\bms_1$ and $\bms_2\bm\beta$ of $A(\bmx)$ are replaced by one column $\bm\alpha\bm\beta$ of $A(\bmy)$. Consequently,
\begin{equation*}
\begin{aligned}
 \delta_{\bmX,\bmY}
 &=\val_q(\bm\alpha\bms_1)+\val_q(\bms_2\bm\beta)
   -\val_q(\bm\alpha\bm\beta)\\
 &=\parenv{\val_q(\bm\alpha)q^{t-p_0}+\val_q(\bms_1)}+\parenv{\val_q(\bms_2)q^{t-p_0}+\val_q(\bm\beta)}\\
 &\quad\quad-\parenv{\val_q(\bm\alpha)q^{t-p_0}+\val_q(\bm\beta)}\\
 &=\val_q(\bms_2)q^{t-p_0}+\val_q(\bms_1)\\
 &=\val_q(\bms_2\bms_1).
\end{aligned}
\end{equation*}
Hence $0\le\delta_{\bmX,\bmY}\le Q-1$. Since $|\bmX|-\abs{\bmY}=1$ in either case, we have $D_{\bmX,\bmY}=W+\delta_{\bmX,\bmY}\in[W,U]$.

(ii) Suppose $\bmy\in\cS_t(\bmx)$. Since $\abs{\bmx}=\abs{\bmy}$, we have $\abs{\bmX}=\abs{\bmY}$, which implies $D_{\bmX,\bmY}=\delta_{\bmX,\bmY}$. If $\bmx=\bmy$, then $\bmX=\bmY$ and hence $D_{\bmX,\bmY}=0$.

Now suppose $\bmx\ne\bmy$. If $p_0=0$, then $A(\bmy)$ is obtained from $A(\bmx)$ by substituting the $\ceilenv{p/t}$-th column. Consequently, $\delta_{\bmX,\bmY}=\val_q(\bms)-\val_q(\bms')\in[-Q+1,Q-1]$. If $p_0>0$, the two adjacent columns $\bm\alpha\bms_1$ and $\bms_2\bm\beta$ of $A(\bmx)$ are replaced by the two adjacent columns $\bm\alpha\bms_1^\prime$ and $\bms_2^\prime\bm\beta$ of $A(\bmy)$. We conclude that
\begin{equation}\label{eq_nedelta}
\begin{aligned}
 \delta_{\bmX,\bmY}
 &=\val_q(\bm\alpha\bms_1)+\val_q(\bms_2\bm\beta)
   -\val_q(\bm\alpha\bms_1^\prime)-\val_q(\bms_2^\prime\bm\beta)\\
 &=\val_q(\bm\alpha)q^{t-p_0}+\val_q(\bms_1)+\val_q(\bms_2)q^{t-p_0}+\val_q(\bm\beta)\\
 &\quad-\parenv{\val_q(\bm\alpha)q^{t-p_0}+\val_q(\bms_1^\prime)+\val_q(\bms_2^\prime)q^{t-p_0}+\val_q(\bm\beta)}\\
 &=\val_q(\bms_1)+\val_q(\bms_2)q^{t-p_0}-\parenv{\val_q(\bms_1^\prime)+\val_q(\bms_2^\prime)q^{t-p_0}}\\
 &=\val_q(\bms_2\bms_1)-\val_q\parenv{\bms_2^\prime\bms_1^\prime}.
\end{aligned}
\end{equation}
This implies $\abs{\delta_{\bmX,\bmY}}\le Q-1$.

Finally, suppose $\bmx\ne\bmy$. We show that $D_{\bmX,\bmY}\ne0$, or equivalently, $\delta_{\bmX,\bmY}\ne0$. Observe that the map $\val_q:\Sigma_q^t\longrightarrow\Sigma_Q$ is injective. For $p_0=0$, $\bms\ne\bms^\prime$ gives $\delta_{\bmX,\bmY}\ne0$ directly. For $p_0>0$, if $\delta_{\bmX,\bmY}=0$, then \eqref{eq_nedelta} implies $\val_q(\bms_2\bms_1)=\val_q\parenv{\bms_2^\prime\bms_1^\prime}$. The injectivity of the map $\val_q$ then gives $\bms_2\bms_1=\bms_2^\prime\bms_1^\prime$, or equivalently, $\bms=\bms^\prime$, a contradiction. This completes the proof.
\end{IEEEproof}

To find a prime $p$ required in \Cref{prop_goalsummary}, we need to first bound $i_2-i_1$, or $g_{i_2}(\bmY)-g_{i_1}(\bmY)$ when $\kappa=0$, or $h_{i_2}(\bmY)-h_{i_1}(\bmY)$ when $\kappa=\ell=1$. To that end, we introduce two functions on sequences over $\Sigma_Q$. For a sequence $\bmZ\in\Sigma_Q^N$ where $N\ge1$, define
\begin{gather}
 F(\bmZ)=\sum_{i=1}^Nw(Z_i)g_i(\bmZ),\label{eq_defF}\\
 T(\bmZ)=\sum_{i=1}^{\abs{\bmZ}}g_i(\bmZ).\label{eq_defT}
\end{gather}
The proof of \Cref{thm_sketch} shows how the two functions help to bound $i_2-i_1$, $g_{i_2}(\bmY)-g_{i_1}(\bmY)$, or $h_{i_2}(\bmY)-h_{i_1}(\bmY)$. The following two lemmas play critical roles in that. 
\begin{lemma}\label{lem_FandT}
Let $\bmY\in\Sigma_Q^N$, and let $\ell,i$ be integers with $\ell\in\{1,2\}$ and $i\in[0,N-\ell]$. For $a_1 a_{2}\in\Sigma_Q^{2}$, set $\bmX=\bmY_{[1,i]}a_1a_2\bmY_{[i+\ell+1,N]}$. Let $D_{\bmX,\bmY}$ be defined in \eqref{eq_deltaDelta}. Then
\begin{equation}\label{eq_Delta}
  D_{\bmX,\bmY}=\sum_{j=1}^{2}w(a_j)-\sum_{j=1}^{\ell}w(Y_{i+j}).
\end{equation}
Denote
\begin{equation}\label{eq_Viell}
 V_{i+\ell}=\sum_{j=i+\ell+1}^Nw(Y_j).
\end{equation}
Let $\kappa$ be the integer in \eqref{eq_deltagN}. Recall $U$ from \eqref{eq_WandU}. There are integers $E$ and $\Lambda$ with $|E|\le3(Q-1)U$ and $|\Lambda|\le3(Q-1)$, such that
\begin{align}
 F(\bmX)-F(\bmY)=D_{\bmX,\bmY}g_i(\bmY)+E+Q\kappa V_{i+\ell},\label{eq_deltaF}\\
 T(\bmX)-T(\bmY)=(2-\ell)\,g_i(\bmY)+\Lambda+Q\kappa(N-i-\ell).\label{eq_deltaT}
\end{align}
Moreover, these integers satisfy $\abs{E-W\Lambda}\le3(Q-1)^2$.
\end{lemma}
\begin{IEEEproof}
We use the notation from the proof of \Cref{lem_gN}.  By \eqref{eq_twog1} and the definition of $D_{\bmX,\bmY}$, it is easy to verify that $D_{\bmX,\bmY}=\sum_{j=1}^{2}w(a_j)-\sum_{j=1}^{\ell}w(Y_{i+j})$.

Let $E=\sum_{j=1}^{2}w(a_j)\lambda_j-\sum_{j=1}^{\ell}w(b_j)\lambda_j^\prime$. It follows from \eqref{eq_defF}, \eqref{eq_Delta}, and \eqref{eq_twog1}--\eqref{eq_twog4} that
\[
\begin{aligned}
 &F(\bmX)-F(\bmY)\\
 =&\sum_{j=1}^{\abs{\bmX}}w(X_j)g_j(\bmX)-\sum_{j=1}^{N}w(Y_j)g_j(\bmY)\\
 =&\sum_{j=1}^{i}w(X_j)g_j(\bmX)+\sum_{j=i+1}^{i+2}w(X_j)g_j(\bmX)+\sum_{j=i+3}^{\abs{\bmX}}w(X_j)g_j(\bmX)\\
 &\;-\sum_{j=1}^{i}w(Y_j)g_j(\bmY)-\sum_{j=i+1}^{i+\ell}w(Y_j)g_j(\bmY)-\sum_{j=i+\ell+1}^{N}w(Y_j)g_j(\bmY)\\
 =&\sum_{j=1}^{2}w(X_{i+j})\parenv{g_i(\bmY)+\lambda_j}+\sum_{j=i+\ell+1}^{N}w(X_{j+e})g_{j+e}(\bmX)\\
 &\;-\sum_{j=1}^{\ell}w(Y_{i+j})\parenv{g_i(\bmY)+\lambda_j^\prime}-\sum_{j=i+\ell+1}^{N}w(Y_j)g_j(\bmY)\\
=&\sum_{j=1}^{2}w(a_j)\parenv{g_i(\bmY)+\lambda_j}
   -\sum_{j=1}^{\ell}w(b_j)\parenv{g_i(\bmY)+\lambda_j^\prime}\\
 &\quad+\sum_{j=i+\ell+1}^Nw(Y_j)
       \parenv{g_{j+e}(\bmX)-g_j(\bmY)}\\
 =&D_{\bmX,\bmY}g_i(\bmY)+E+Q\kappa V_{i+\ell}.
\end{aligned}
\]
Let $\Lambda=\sum_{j=1}^{2}\lambda_j-\sum_{j=1}^{\ell}\lambda_j^\prime$. A similar argument gives
\begin{equation*}
\begin{aligned}
 T(\bmX)-T(\bmY)
 &=(2-\ell)g_i(\bmY)+\sum_{j=1}^{2}\lambda_j-\sum_{j=1}^{\ell}\lambda_j^\prime
   +Q\kappa(N-i-\ell)\\
   &=(2-\ell)g_i(\bmY)+\Lambda
   +Q\kappa(N-i-\ell).
\end{aligned}
\end{equation*}

We next bound $\abs{E}$ and $\abs{\Lambda}$. Notice that $0\le\lambda_j,\lambda^{\prime}_j\le j(Q-1)$ on their respective index sets. Therefore,
\[
\begin{aligned}
 0\le\sum_{j=1}^{2}w(a_j)\lambda_j
 &\le U(Q-1)\frac{2(2+1)}2\le3(Q-1)U,\\
 0\le\sum_{j=1}^{\ell}w(b_j)\lambda^{\prime}_j
 &\le U(Q-1)\frac{\ell(\ell+1)}2\le3(Q-1)U,
\end{aligned}
\]
which implies $\abs{E}\le 3(Q-1)U$. Finally, since $\sum_{j=1}^{2}\lambda_j,\sum_{j=1}^{\ell}\lambda_j^\prime\in[0,3(Q-1)]$, we obtain $\abs{\Lambda}\le3(Q-1)$.

Finally, the definitions of $E$ and $\Lambda$ and the identity $w(a)=W+a$ give $E-W\Lambda=\sum_{j=1}^2a_j\lambda_j-\sum_{j=1}^{\ell}b_j\lambda^\prime_j$. Each sum on the right belongs to $[0,3(Q-1)^2]$, because $a_j,b_j\in\Sigma_Q$ and $0\le\lambda_j,\lambda^\prime_j\le j(Q-1)$ on their respective index sets. Thus $\abs{E-W\Lambda}\le3(Q-1)^2$.
\end{IEEEproof}

Recall from \eqref{eq_QN} that $N_n=\ceilenv{n/t}$ for positive integers $n$ and $t$ with $n>t$. Denote
\begin{equation}\label{eq_Mn}
    M_n=6QU(N_n+1)+1
\end{equation}

\begin{lemma}\label{lem_parrecovery}
Let $\bmx\in\Sigma_q^n$ where $n>t$, and let
$\bmX$ be its $t$-grouped sequence. Suppose that the following two values are given:
\[
 \lwt{\bmX}\bmod{2Q-1},\;
 F(\bmX)\bmod{M_n}.
\]
Given any $\bmy\in\cD_t(\bmx)\cup\cS_t(\bmx)$, one can determine the exact values of $D_{\bmX,\bmY}$ and $F(\bmX)-F(\bmY)$, where $\bmY$ is the $t$-grouped sequence of $\bmy$.
\end{lemma}
\begin{IEEEproof}
Let $N=\abs{\bmY}$. By \Cref{lem_inducederror}, there is an integer $i\in[0,N-\ell]$ such that $\bmX$ can be written in the form \eqref{eq_reconstruction}. Let $e=2-\ell$, with $\ell$ as in~\eqref{eq_ell}. Since $\lwt{\bmX}\bmod{2Q-1}$ is given, we can compute $\delta_{\bmX,\bmY}\bmod{2Q-1}=\parenv{\lwt{\bmX}-\lwt{\bmY}}\bmod{2Q-1}$. On the other hand, Lemma~\ref{lem_deltaD} gives $\abs{\delta_{\bmX,\bmY}}\le(Q-1)$. Thus the value of $\delta_{\bmX,\bmY}$ can be uniquely determined. Then we can obtain
$D_{\bmX,\bmY}=We+\delta_{\bmX,\bmY}$. Denote $D=D_{\bmX,\bmY}$.

Let $V_{i+\ell}$ be defined as in \eqref{eq_Viell}. \Cref{lem_gN,lem_FandT} ensure that there are integers $\kappa$ and $E$ with $\abs{\kappa}\le 2$ and $\abs{E}\le 3(Q-1)U$ such that $F(\bmX)-F(\bmY)=Dg_i(\bmY)+E+Q\kappa V_{i+\ell}$. Since $\abs{D}\le U$ by \Cref{lem_deltaD}, $N\le N_n$,
$0\le g_{i}(\bmY)\le(Q-1)N$, and
$0\le V_{i+\ell}\le UN$, we obtain
$$
\begin{aligned}
 \abs{F(\bmX)-F(\bmY)}
 &\le \abs{D}g_{i}(\bmY)+|E|
        +Q|\kappa|V_{i+\ell}\\
 &\le U(Q-1)N_n+3(Q-1)U+2QUN_n\\
 &=3QU(N_n+1)-U(N_n+3)<3QU(N_n+1).
\end{aligned}
$$
On the other hand, we can compute $\parenv{F(\bmX)-F(\bmY)}\bmod{M_n}$ because $F(\bmX)\bmod{M_n}$ is given. Therefore, the value of $F(\bmX)-F(\bmY)$ can be determined.
\end{IEEEproof}

Let $p$ be the least prime greater than $\max\mathset{10,2(Q-1)(3Q-2)}$.
As will be clear from the proof of \Cref{thm_sketch}, the prime $p$ satisfies the requirement of \Cref{prop_goalsummary}. Since $Q=q^t$ depends only on the fixed parameters $q,t$, the prime $p$ is also fixed. The following observation will be helpful in the proof of \Cref{thm_sketch}.
\begin{observation}\label{obs_prime}
    The choice of $p$ gives $p>10(Q-1)$ and 
    \begin{equation*}
        \frac{6(Q-1)^2(6Q^2-4Q+1)}{WQ}<p.
    \end{equation*}
\end{observation}
\begin{IEEEproof}
    The first bound $p>10(Q-1)$ follows immediately from the fact $\max\mathset{10,2(Q-1)(3Q-2)}\ge 10(Q-1)$ for all $Q\ge2$. For $Q=2$, we have $6(Q-1)^2(6Q^2-4Q+1)/(WQ)=51/5<11=p$. For $Q=3$, we have $6(Q-1)^2(6Q^2-4Q+1)/(WQ)=344/13<29=p$. For $Q\ge4$, we have $6Q^2-4Q+1<4W$ and hence
    $$
    \frac{6(Q-1)^2(6Q^2-4Q+1)}{WQ}<\frac{24(Q-1)^2}{Q}\le2(Q-1)(3Q-2)<p.
    $$
    This completes the proof.
\end{IEEEproof}

In \Cref{prop_goalsummary}, we also need \eqref{eq_localmod1}, \eqref{eq_localmod2}, or \eqref{eq_localmod3}. This motivates us to define nine functions as follows. For any $\bmZ\in\Sigma_Q^N$ where $N\ge1$, define
\begin{equation}\label{eq_Gj}
    G_j(\bmZ)\triangleq\sum_{i=1}^Ng_i(\bmZ)^j\bmod p
\end{equation}
for every $j\in[7]$, and
\begin{equation}\label{eq_Hj}
    H_j(\bmZ)\triangleq\sum_{i=1}^Nh_i(\bmZ)^j\bmod p
\end{equation}
for $j\in\{2,3\}$.
Let $n>t$. For any $\bmx\in\Sigma_q^n$ with $t$-grouped sequence $\bmX$, define
\begin{equation*}
 \mathsf{S}_n(\bmx)\triangleq
 \parenv{\lwt{\bmX}\bmod{2Q-1},\ \frac{g_{N_n+1}(\bmX)}{Q}\bmod5,\
 F(\bmX)\bmod M_n,\ G_1(\bmX),\ldots,G_7(\bmX),H_2(\bmX),H_3(\bmX)}.
\end{equation*}
The value of $\mathsf{S}_n(\bmx)$ belongs to the set $\mathbb{Z}_{2Q-1}\times\mathbb{Z}_5\times\mathbb{Z}_{M_n}\times\parenv{\mathbb{Z}_p}^9$, which has size $5(2Q-1)M_np^9$.

Now we are ready to present the main result of this section.
\begin{theorem}\label{thm_sketch}
Let $\bmx^{(1)},\bmx^{(2)}\in\Sigma_q^n$ where $n>t\ge 1$. If $\mathsf{S}_n\parenv{\bmx^{(1)}}=\mathsf{S}_n\parenv{\bmx^{(2)}}$ and $\cE_t\parenv{\bmx^{(1)}}\cap\cE_t\parenv{\bmx^{(2)}}\ne\emptyset$, then $\bmx^{(1)}=\bmx^{(2)}$.
\end{theorem}
\begin{IEEEproof}
Let $\bmy\in\cE_t\parenv{\bmx^{(1)}}\cap\cE_t\parenv{\bmx^{(2)}}$. By \Cref{prop_reducederror}, it suffices to assume $\bmy\in\parenv{\cD_t\parenv{\bmx^{(1)}}\cap\cD_t\parenv{\bmx^{(2)}}}\cup\parenv{\cS_t\parenv{\bmx^{(1)}}\cap\cS_t\parenv{\bmx^{(2)}}}$. Denote the $t$-grouped sequences of $\bmx^{(1)}$, $\bmx^{(2)}$ and $\bmy$ by $\bmX^{(1)}$, $\bmX^{(2)}$ and $\bmY$, respectively. Put $N=\abs{\bmY}$. Let
$D=D_{\bmX^{(1)},\bmY}$, $\kappa=\parenv{g_{N_n+1}\parenv{\bmX^{(1)}}-g_{N+1}(\bmY)}/Q$ and $\Delta_F=F\parenv{\bmX^{(1)}}-F(\bmY)$.

Notice that $\abs{\bmX^{(1)}}=\abs{\bmX^{(2)}}=N_n$. The equality $\mathsf{S}_n\parenv{\bmx^{(1)}}=\mathsf{S}_n\parenv{\bmx^{(2)}}$ gives $g_{N_n+1}\parenv{\bmX^{(1)}}/Q\equiv g_{N_n+1}\parenv{\bmX^{(2)}}/Q\pmod{5}$, $\lwt{\bmX^{(1)}}\equiv\lwt{\bmX^{(2)}}\pmod{2Q-1}$ and $F\parenv{\bmX^{(1)}}\equiv F\parenv{\bmX^{(2)}}\pmod{M_n}$. Then it follows from \Cref{lem_gN} and \Cref{lem_parrecovery} that $\kappa=\parenv{g_{N_n+1}\parenv{\bmX^{(2)}}-g_{N+1}(\bmY)}/Q$, $D=D_{\bmX^{(2)},\bmY}$, and $\Delta_F=F\parenv{\bmX^{(2)}}-F(\bmY)$. By~\Cref{lem_deltaD}, it holds that $0\le\abs{D}\le U$, and that $D=0$ if and only if $\bmx^{(1)}=\bmy=\bmx^{(2)}$. Therefore, assume $1\le|D|\le U$.

The rest of this proof uses the notation introduced in \Cref{sec_sufficondition}. In particular, there are integers $0\le i_1\le i_2\le N-\ell$ and
$\bma^{(1)},\bma^{(2)}\in\Sigma_Q^2$ such that $\bmX^{(r)}=\bmY_{[1,i_r]}\bma^{(r)}\bmY_{[i_r+\ell+1,N]}$ for each $r\in[2]$, where $\ell$ is given by~\eqref{eq_ell}. By \Cref{lem_FandT}, there are integers $E_1$, $E_2$, $\Lambda_1$, $\Lambda_2$ with $|E_r|\le3(Q-1)U$, $\abs{\Lambda_r}\le 3(Q-1)$, and $\abs{E_r-W\Lambda_r}\le3(Q-1)^2$ for every $r\in[2]$, such that $\Delta_F=Dg_{i_1}(\bmY)+E_1+Q\kappa V_{i_1+\ell}=Dg_{i_2}(\bmY)+E_2+Q\kappa V_{i_2+\ell}$. This yields
\begin{equation}\label{eq_DeltaFDiff}
 Q\kappa\sum_{u=i_1+\ell+1}^{i_2+\ell}w(Y_u)
 =D\parenv{g_{i_2}(\bmY)-g_{i_1}(\bmY)}+E_2-E_1.
\end{equation}

For every $\kappa\ne0$, the left side of \eqref{eq_DeltaFDiff} has absolute value at least $QW(i_2-i_1)$ because $\abs{\kappa}\ge1$ and $w(Y_u)\ge W$ for every $u$. On the other hand, since $\abs{D}\le U$ and $0\le g_{i_2}(\bmY)-g_{i_1}(\bmY)\le (i_2-i_1)(Q-1)$, it holds that
$$
\abs{D\bigl(g_{i_2}(\bmY)-g_{i_1}(\bmY)\bigr)+E_2-E_1}\le \abs{D}\parenv{g_{i_2}(\bmY)-g_{i_1}(\bmY)}+\abs{E_1}+\abs{E_2}\le U(Q-1)(i_2-i_1)+6(Q-1)U.
$$
Therefore, equality \eqref{eq_DeltaFDiff} gives $\sparenv{QW-U(Q-1)}(i_2-i_1)\le 6(Q-1)U$. Since $QW-(Q-1)U=Q^2$, we obtain
\begin{equation}\label{eq_idifference}
 i_2-i_1\le\frac{6(Q-1)U}{Q^2}.
\end{equation}
Equation \eqref{eq_deltaT} gives
\begin{equation}\label{eq_delta2T}
    T\parenv{\bmX^{(2)}}-T\parenv{\bmX^{(1)}}=(2-\ell)\parenv{g_{i_2}(\bmY)-g_{i_1}(\bmY)}+\Lambda_2-\Lambda_1-Q\kappa(i_2-i_1).
\end{equation}
Since $w(a)=W+a$ for every $a\in\Sigma_Q$, it follows from \eqref{eq_DeltaFDiff} that
\begin{equation}\label{eq_DeltaFDiff2}
    QW\kappa(i_2-i_1)+Q\kappa\sum_{u=i_1+\ell+1}^{i_2+\ell}Y_u=D\parenv{g_{i_2}(\bmY)-g_{i_1}(\bmY)}+E_2-E_1.
\end{equation}
Combining \eqref{eq_delta2T} and \eqref{eq_DeltaFDiff2}, we obtain
\begin{equation}\label{eq_deltaW2T}
W\parenv{T(\bmX^{(2)})-T(\bmX^{(1)})}
=Q\kappa\sum_{u=i_1+\ell+1}^{i_2+\ell}Y_u-\parenv{D-(2-\ell)W}\parenv{g_{i_2}(\bmY)-g_{i_1}(\bmY)}-(E_2-W\Lambda_2)+(E_1-W\Lambda_1).
\end{equation}
By \Cref{lem_deltaD}, we have $\abs{D-(2-\ell)W}\le Q-1$. Recall from \eqref{eq_WandU} that $U=2Q^2-Q$. Then it follows from \eqref{eq_idifference}, \eqref{eq_deltaW2T} and \Cref{obs_prime} that
\begin{equation}\label{eq_abs2T}
\abs{T(\bmX^{(2)})-T(\bmX^{(1)})}
\le\frac{(Q-1)(3Q-1)(i_2-i_1)+6(Q-1)^2}{W}\le\frac{6(Q-1)^2(6Q^2-4Q+1)}{WQ}<p.
\end{equation} 
Since $G_1(\bmX^{(1)})=G_1(\bmX^{(2)})$, it follows from \eqref{eq_defT} and \eqref{eq_abs2T} that $T(\bmX^{(1)})=T(\bmX^{(2)})$. Then \eqref{eq_delta2T} becomes
\begin{equation}\label{eq_equal2T}
    Q\kappa(i_2-i_1)=(2-\ell)\parenv{g_{i_2}(\bmY)-g_{i_1}(\bmY)}+\Lambda_2-\Lambda_1.
\end{equation}
This equality holds for every $\kappa\ne0$ and $\ell\in\{1,2\}$.

By \Cref{prop_goalsummary}, to complete the proof, it remains to show that at least one of \ref{P1'}, \ref{P2'}, and \ref{P3'} is satisfied. The argument is divided into three cases.

\textbf{Case 1:} $\kappa=0$.

We verify \ref{P2'}. First, notice that $p>2+\ell$ because $\ell\le 2$. If $\ell=1$, then $D\ge W$ by \eqref{eq_ell} and \Cref{lem_deltaD}. Since $W>3(Q-1)$ by \eqref{eq_WandU}, we have $U/W<4/3$. Equation~\eqref{eq_DeltaFDiff} and $p>10(Q-1)$ give
$$
0\le g_{i_2}(\bmY)-g_{i_1}(\bmY)=\frac{\abs{E_1-E_2}}{D}
\le\frac{6(Q-1)U}{W}<8(Q-1)<p-2(Q-1).
$$
If $\ell=2$, equation~\eqref{eq_deltaT} gives $T(\bmX^{(2)})-T(\bmX^{(1)})=\Lambda_2-\Lambda_1$, whose absolute value is at most $6(Q-1)<p$. Notice that $G_1\parenv{\bmX^{(r)}}=T\parenv{\bmX^{(r)}}\pmod{p}$ for $r\in[2]$. Thus, it follows from the equality $G_1(\bmX^{(1)})=G_1(\bmX^{(2)})$ that $T(\bmX^{(1)})=T(\bmX^{(2)})$ and $\Lambda_1=\Lambda_2$. This implies $\abs{E_1-E_2}=\abs{(E_1-W\Lambda_1)-(E_2-W\Lambda_2)}\le6(Q-1)^2$. Then using \eqref{eq_DeltaFDiff} and the fact $|D|\ge1$, we obtain 
$$
0\le g_{i_2}(\bmY)-g_{i_1}(\bmY)
\le|D|\parenv{g_{i_2}(\bmY)-g_{i_1}(\bmY)}
=|E_1-E_2|\le6(Q-1)^2<p-2(Q-1).
$$

Finally, \Cref{lem_multisetgh}~(ii) gives $\cM_g\parenv{\bmX^{(r)}}\uplus\cB_r^g=\cM_g(\bmY)\uplus\cA_r^g$ and therefore,
\begin{equation}\label{eq_powerg}
    \sum_{z\in\cM_g\parenv{\bmX^{(r)}}}z^j+\sum_{z\in\cB_r^g}z^j-\sum_{z\in\cA_r^g}z^j=\sum_{z\in\cM_g\parenv{\bmY}}z^j
\end{equation}
for every $r\in[2]$ and every $j\in[2+\ell]$. Since $G_j\parenv{\bmX^{(1)}}=G_j\parenv{\bmX^{(2)}}$ and $G_j\parenv{\bmX^{(r)}}=\sum_{z\in\cM_g\parenv{\bmX^{(r)}}}z^j\pmod{p}$, we obtain from \eqref{eq_powerg} that
\begin{equation*}
 \sum_{z\in\cA_1^g\uplus\cB_2^g}z^j
 \equiv\sum_{z\in\cA_2^g\uplus\cB_1^g}z^j\pmod p.
\end{equation*}
This proves \ref{P2'}.

\textbf{Case 2:} $\parenv{\kappa,\ell}=(1,1)$.

We verify \ref{P3'}. By the choice of $p$, we have $p>3$. Substituting $(\kappa,\ell)=(1,1)$ in \eqref{eq_equal2T} yields $Q(i_2-i_1)=g_{i_2}(\bmY)-g_{i_1}(\bmY)+\Lambda_2-\Lambda_1$. Combining this with \eqref{eq_defh}, we obtain $0\le h_{i_2}(\bmY)-h_{i_1}(\bmY)
=\Lambda_2-\Lambda_1\le6(Q-1)<p-2Q$. The last inequality follows from $p>10(Q-1)$.
 
Finally, \Cref{lem_multisetgh}~(iii) gives $\cM_h\parenv{\bmX^{(r)}}\uplus\cB_r^h=\cM_h(\bmY)\uplus\cA_r^h$ and therefore,
\begin{equation}\label{eq_powerh}
    \sum_{z\in\cM_h\parenv{\bmX^{(r)}}}z^j+\sum_{z\in\cB_r^h}z^j-\sum_{z\in\cA_r^h}z^j=\sum_{z\in\cM_h\parenv{\bmY}}z^j
\end{equation}
for every $r\in[2]$ and every $j\in[3]$. By \eqref{eq_defh} and \eqref{eq_defT}, we have
\begin{equation*}
    \sum_{u=1}^{N_n}h_u\parenv{\bmX^{(r)}}
=Q\frac{N_n(N_n+1)}{2}-T\parenv{\bmX^{(r)}}.
\end{equation*}
The line above \eqref{eq_equal2T} gives $T\parenv{\bmX^{(1)}}=T\parenv{\bmX^{(2)}}$. Therefore,
\begin{equation}\label{eq_equalsumhr}
    \sum_{u=1}^{N_n}h_u\parenv{\bmX^{(1)}}\equiv\sum_{u=1}^{N_n}h_u\parenv{\bmX^{(2)}}\pmod{p}.
\end{equation}
Moreover, the equality $\mathsf{S}_n\parenv{\bmx^{(1)}}=\mathsf{S}_n\parenv{\bmx^{(2)}}$ gives $H_2\parenv{\bmX^{(1)}}=H_2\parenv{\bmX^{(2)}}$ and $H_3\parenv{\bmX^{(1)}}=H_3\parenv{\bmX^{(2)}}$. Combining this with \eqref{eq_powerh} and \eqref{eq_equalsumhr}, we obtain
\begin{equation*}
 \sum_{z\in\cA_1^h\uplus\cB_2^h}z^j
 \equiv\sum_{z\in\cA_2^h\uplus\cB_1^h}z^j\pmod p
\end{equation*}
for each $j\in[3]$, since $\sum_{u=1}^{N_n}h_u\parenv{\bmX^{(r)}}^j=\sum_{z\in\cM_h\parenv{\bmX^{(r)}}}z^j$ for every $r\in[2]$ and $j\in[3]$. This proves \ref{P3'}.

\textbf{Case 3:} $\kappa\ne0$ and $\parenv{\kappa,\ell}\ne(1,1)$.

We verify \ref{P1'}. We first prove $i_2-i_1\le 5$.
If $\bmy\in\cS_t\parenv{\bmx^{(1)}}\cap\cS_t\parenv{\bmx^{(2)}}$, then $\ell=2$. In this case, it follows from \eqref{eq_equal2T} and the fact $\kappa\ne0$ that $Q(i_2-i_1)\le\abs{\Lambda_2-\Lambda_1}\le6(Q-1)$ and thus $i_2-i_1\le 5$.
If $\bmy\in\cD_t\parenv{\bmx^{(1)}}\cap\cD_t\parenv{\bmx^{(2)}}$, then $\ell=1$, implying $\kappa\notin\{0,1\}$ because $(\kappa,\ell)\ne(1,1)$ and $\kappa\ne0$.
If $\kappa\le-1$, then
$\abs{Q\kappa(i_2-i_1)-(g_{i_2}(\bmY)-g_{i_1}(\bmY))}\ge Q(i_2-i_1)$.
If $\kappa\ge2$, then
$Q\kappa(i_2-i_1)-(g_{i_2}(\bmY)-g_{i_1}(\bmY))\ge(Q+1)(i_2-i_1)$ since $g_{i_2}(\bmY)-g_{i_1}(\bmY)\le(Q-1)(i_2-i_1)$.
Equation~\eqref{eq_equal2T} therefore again gives $i_2-i_1\le 5$.

Put $I=[i_1+1,i_2+2]$ and $s=|I|=i_2-i_1+2\le7$. By the choice of $p$, we have $s(Q-1)<p$. Combining \Cref{lem_multisetgh}~(i) with the fact that $G_j\parenv{\bmX^{(1)}}=G_j\parenv{\bmX^{(2)}}$
for every $j\in[7]$, we obtain
\begin{equation}\label{eq_gpowercase3}
 \sum_{u\in I}g_u\parenv{\bmX^{(1)}}^j
 \equiv
 \sum_{u\in I}g_u\parenv{\bmX^{(2)}}^j
 \pmod p
\end{equation}
for every $j\in[s]$. For every $r\in[2]$, we have
$g_{i_1}\parenv{\bmX^{(r)}}=g_{i_1}(\bmY)$ by the third line of \eqref{eq_twog1}.
It then follows from \eqref{eq_defgbasic} that
$$
 0\le g_u\parenv{\bmX^{(r)}}-g_{i_1}(\bmY)
 \le(u-i_1)(Q-1)\le s(Q-1)
$$
for every $u\in I$. This proves \ref{P1'}.
\end{IEEEproof}

Recall that for every $\bmx\in\Sigma_q^n$, the value of $\mathsf{S}_n(\bmx)$ belongs to the set $\mathbb{Z}_{2Q-1}\times\mathbb{Z}_5\times\mathbb{Z}_{M_n}\times\parenv{\mathbb{Z}_p}^9$. We have the following corollary.
\begin{corollary}\label{cor_thecode}
Let $q$, $t$ and $n$ be as in \Cref{thm_sketch}. For any fixed $\bm\theta\in\mathbb{Z}_{2Q-1}\times\mathbb{Z}_5\times\mathbb{Z}_{M_n}\times\parenv{\mathbb{Z}_p}^9$, if
$$
\cC(n;q,t,\bm\theta)\triangleq\mathset{\bmx\in\Sigma_q^n:\mathsf{S}_n(\bmx)=\bm\theta}
$$
is not empty, then $\cC(n;q,t,\bm\theta)$ is a $t$-burst edit correcting code. Moreover, there is some $\bm\theta_0$ such that $\rho\parenv{\cC(n;q,t,\bm\theta_0)}\le\log n+O_{q,t}(1)$.
\end{corollary}
\begin{IEEEproof}
    The error-correction property follows immediately from \Cref{def_bursteditcode}, \Cref{prop_reducederror}, and \Cref{thm_sketch}. The nonempty members of the family $\mathset{\cC(n;q,t,\bm\theta):\bm\theta\in\mathbb{Z}_{2Q-1}\times\mathbb{Z}_5\times\mathbb{Z}_{M_n}\times\parenv{\mathbb{Z}_p}^9}$ form a partition of $\Sigma_q^n$. By the pigeonhole principle, there exists some $\bm\theta_0$ such that
    $$
    \abs{\cC(n;q,t,\bm\theta_0)}\ge\frac{q^n}{5(2Q-1)M_np^9},
    $$
    or equivalently, $\rho\parenv{\cC(n;q,t,\bm\theta_0)}\le\log\parenv{5(2Q-1)M_np^9}=\log n+O_{q,t}(1)$.
\end{IEEEproof}

The above proof does not give an efficient way to choose $\bm\theta_0$ or to encode messages into a prescribed nonempty class $\cC(n;q,t,\bm\theta)$.
Section~\ref{sec_systematiccode} gives a systematic encoder with the same asymptotic redundancy bound.
We first give \Cref{alg_decoder1}, which will be used there.
For a fixed $\bm\theta$, it defines
$\Dec_{n,\bm\theta}:\Sigma_q^*\longrightarrow\cC(n;q,t,\bm\theta)\cup\{\perp\}$,
where $\perp$ denotes decoding failure.
\begin{proposition}\label{prop_decoder1}
   If $\bmy\in\cE_t(\bmx)$ for a codeword $\bmx\in\cC(n;q,t,\bm\theta)$, then \Cref{alg_decoder1} outputs $\bmx$. Otherwise, it outputs  $\perp$.
\end{proposition}
\begin{algorithm*}[!t]
\DontPrintSemicolon
\SetAlgoLined
\KwIn {A received sequence $\bmy\in\Sigma_q^*$. Use the parameters of \Cref{cor_thecode}.}
\KwOut {A codeword $\bmz\in\cC(n;q,t,\bm\theta)$, or $\perp$ for failure.}
\textbf{Initialization:}\;
$n^\prime\gets \abs{\bmy}$; $\temp\gets0$; $i\gets 0$; fix an ordering of sequences in $\Sigma_q^t$: $\bmv^{(1)},\ldots,\bmv^{(q^t)}$.\;
\eIf{$n^\prime=n-t$}
{
\While{$\temp=0$ and $i\le n^\prime$}
{
$j\gets 1$\;
\While{$\temp=0$ and $j\le q^t$}
{$\bmz\gets\bmy_{[1,i]}\bmv^{(j)}\bmy_{[i+1,n^\prime]}$\;
\eIf{$\mathsf{S}_n(\bmz)=\bm\theta$}
{
$\temp\gets 1$
}
{
$j\gets j+1$
}
}
$i\gets i+1$
}
}
{
\eIf{$n^\prime=n+t$}
{
\While{$\temp=0$ and $i\le n^\prime-t$}
{
$\bmz\gets\bmy_{[1,i]}\bmy_{[i+t+1,n^\prime]}$\;
\eIf{$\mathsf{S}_n(\bmz)=\bm\theta$}
{
$\temp\gets1$
}
{
$i\gets i+1$
}
}
}
{
\If{$n^\prime=n$}
{
\While{$\temp=0$ and $i\le n^\prime-t$}
{$j\gets1$\;
\While{$\temp=0$ and $j\le q^t$}
{
$\bmz\gets\bmy_{[1,i]}\bmv^{(j)}\bmy_{[i+t+1,n^\prime]}$\;
\eIf{$\mathsf{S}_n(\bmz)=\bm\theta$}
{$\temp\gets1$}
{$j\gets j+1$}
}
$i\gets i+1$
}
}
}
}
\If{$\temp=0$}
{$\bmz\gets\perp$}
\Return{$\bmz$}
\caption{$\Dec_{n,\bm\theta}$: decoder for $\cC\parenv{n;q,t,\bm\theta}$}
\label{alg_decoder1}
\end{algorithm*}
\begin{IEEEproof}
 Write $\cC=\cC(n;q,t,\bm\theta)$ and $n^{\prime}=|\bmy|$.

 We first describe \Cref{alg_decoder1}. The algorithm initializes the variable $\temp$ at $0$. In Lines 3, 17, and 27, the algorithm checks whether $n^\prime\in\{n-t,n,n+t\}$. If $n^\prime=n-t$, it is possible that $\bmy\in\cD_t(\bmx)$ for some $\bmx\in\cC$. Therefore, the algorithm runs Lines 4--15 to search for a sequence $\bmz$ in $\cI_t(\bmy)$ that satisfies $\mathsf{S}_n(\bmz)=\bm\theta$. Once such a sequence is found, it updates $\temp$ to $1$ and the two while loops in Lines 4 and 6 end. If $n^\prime=n+t$, it is possible that $\bmy\in\cI_t(\bmx)$ for some $\bmx\in\cC$. Therefore, the algorithm runs Lines 18--25 to search for a sequence $\bmz$ in $\cD_t(\bmy)$ that satisfies $\mathsf{S}_n(\bmz)=\bm\theta$. Once such a sequence is found, it updates $\temp$ to $1$ and the while loop ends. If $n^\prime=n$, it is possible that $\bmy\in\cS_t(\bmx)$ for some $\bmx\in\cC$. Therefore, the algorithm runs Lines 28--39 to search for a sequence $\bmz$ in $\cS_t(\bmy)$ that satisfies $\mathsf{S}_n(\bmz)=\bm\theta$. Once such a sequence is found, it updates $\temp$ to $1$ and the two while loops end. If $n^\prime\notin\{n-t,n,n+t\}$, then $\bmy\notin\cE_t(\bmx)$ for any $\bmx\in\Sigma_q^n$. Thus the value of $\temp$ is still $0$.

 In Line 43, the value $0$ of $\temp$ means that there is no codeword $\bmx\in\cC$ satisfying $\bmy\in\cE_t(\bmx)$, while the value $1$ of $\temp$ means that there is such a codeword. Therefore, in Line 46, the algorithm outputs a codeword in $\cC$ or the symbol $\perp$.

 Now suppose $\bmy\in\cE_t(\bmx)$ for a codeword $\bmx\in\cC$. Then it must be that $n^\prime\in\{n-t,n,n+t\}$. The value of $n^\prime$ determines whether $\bmy\in\cD_t(\bmx)$, $\bmy\in\cI_t(\bmx)$, or $\bmy\in\cS_t(\bmx)$. If $\bmy\in\cD_t(\bmx)$, then by \Cref{cor_thecode}, $\bmx$ is the unique sequence in $\cI_t(\bmy)\cap\cC$. Consequently, the sequence $\bmz$ found in Lines 6--13 must be $\bmx$. Similarly, if $\bmy\in\cI_t(\bmx)$ or $\bmy\in\cS_t(\bmx)$, the sequence found in Lines 18--25 or Lines 28--39 must be $\bmx$. Therefore, the output is the original codeword $\bmx$.

 Finally, suppose $\bmy\notin\cE_{t}(\bmx)$ for any $\bmx\in\cC$. Then the algorithm can not find a sequence $\bmz\in\Sigma_q^n$ such that $\bmy\in\cE_t(\bmz)$ and $\mathsf{S}_n(\bmz)=\bm\theta$. The value of $\temp$ will not be updated and the output is therefore $\perp$. This completes the proof.
\end{IEEEproof}

\section{A Systematic Code}\label{sec_systematiccode}
In this section, we construct a systematic $t$-burst edit correcting code in $\Sigma_q^n$ with redundancy $\log n+O_{q,t}(1)$.
Throughout this section, $q\ge2$ and $m>t\ge1$ are integers, and the
encoder and decoder both know the message length $m$.

For each integer $d\ge1$, define the map
\begin{equation}\label{eq_dig}
\begin{aligned}
    \dig_{q,d}:&\sparenv{0,q^d-1}\longrightarrow\Sigma_q^d\\
    &\quad\quad\quad\quad x\mapsto x_1\cdots x_d
\end{aligned}
\end{equation}
where $x_1,\ldots,x_d\in\Sigma_q$ and $\sum_{j=1}^d x_jq^{j-1}=x$. Clearly, $\dig_{q,d}$ is a bijection.

For a message $\bmu\in\Sigma_q^m$, let $\bm U$ be its $t$-grouped sequence over $\Sigma_Q$, where $Q=q^t$. Since $m>t$, its length is $N_m=\ceilenv{m/t}\ge2$. Let
$M_m=6QU(N_m+1)+1$ as in~\eqref{eq_Mn}. We use the same prime $p$ from~\Cref{sec_construction}, since it depends only on $q$ and $t$. Recall that
$Q\mid g_{N_m+1}(\bm U)$.
Denote $\theta_{\bmU}=(g_{N_m+1}(\bm U)/Q)\bmod 5$. Recall $G_j(\bmU)$ ($j\in[7]$) and $H_j(\bmU)$ ($j\in\{2,3\}$) from \eqref{eq_Gj} and \eqref{eq_Hj}. Write
$$
\parenv{\nu_1^{\bmU},\ldots,\nu_9^{\bmU}}=(G_1(\bm U),\ldots,G_7(\bm U),H_2(\bm U),H_3(\bm U)).
$$
Define $b_{\bmU}=\theta_{\bmU}+5\sum_{j=1}^{9}\nu_j^{\bmU}p^{j-1}$. Since $0\le\theta_{\bmU}<5$ and $0\le \nu_j^{\bmU}<p$ for every $j\in[9]$, we have $0\le b_{\bmU}<5p^9$. Let $d_{\rm L}=\ceilenv{\log_q(2Q-1)}$, $d_{\rm F}=\ceilenv{\log_q M_m}$, and $d_{\rm R}=\ceilenv{\log_q(5p^9)}$.
Define the following three $q$-ary sequences:
\begin{equation}\label{eq_zLzFzR}
\begin{aligned}
\bm{z}_{\rm L}(\bmu)&=\dig_{q,d_{\rm L}}
  \parenv{\lwt{\bm U}\bmod 2Q-1},\\
\bm{z}_{\rm F}(\bmu)&=\dig_{q,d_{\rm F}}
  \parenv{F(\bm U)\bmod M_m},\\
\bm{z}_{\rm R}(\bmu)&=\dig_{q,d_{\rm R}}\parenv{b_{\bmU}}.
\end{aligned}
\end{equation}
Denote $\Phi_m(\bmu)=\bm{z}_{\rm L}(\bmu)\bm{z}_{\rm F}(\bmu)
\bm{z}_{\rm R}(\bmu)$. Clearly, $\Phi_m(\bmu)\in\Sigma_q^{d_{\rm L}+d_{\rm F}+d_{\rm R}}$ and it represents $\mathsf{S}_m(\bmu)$.

The encoder $\Enc_m$ and the resulting code are defined below.
\begin{construction}\label{cons_systematic}
Let $n= m+t+1+d_{\rm L}+d_{\rm F}+d_{\rm R}$. For $\bmu\in\Sigma_q^m$, denote
\begin{equation}\label{eq_encoder}
  \Enc_m(\bmu)=\bmu\,0^t1\,\Phi_m(\bmu).
\end{equation}
Define the code $\cC_2\parenv{n;q,t}=\mathset{\Enc_m(\bmu):\bmu\in\Sigma_q^m}$.
\end{construction}

Every codeword has length $n$ and contains the message as its first $m$ symbols. Thus $\Enc_m$ is injective, which gives $\abs{\cC_2\parenv{n;q,t}}=q^m$ and $\rho\parenv{\cC_2\parenv{n;q,t}}=(t+1+d_{\rm L}+d_{\rm F}+d_{\rm R})\log q$. For fixed $q$ and $t$, the two integers $d_{\rm L}$ and $d_{\rm R}$ are constant. Since $M_m=\Theta_{q,t}(m)$, we also have $d_{\rm F}=\log_q m+O_{q,t}(1)$. Consequently $n=m+O_{q,t}(\log m)$ and the redundancy of $\cC_2\parenv{n;q,t}$ is
$\log m+O_{q,t}(1)=\log n+O_{q,t}(1)$ when $m$ is sufficiently large.
For example, when $q=2$, $t=1$, and $m=1000$, we have
$M_m=72073$, $p=11$, $(d_{\rm L},d_{\rm F},d_{\rm R})
=(2,17,34)$, and $n=1000+2+53=1055$.

\vspace{5pt}
To prove the error correction property of $\cC_2\parenv{n;q,t}$, we will establish a decoder for it. Suppose $\bmc=\Enc_m(\bmu)$ for some $\bmu\in\Sigma_q^m$. By the definition of $\Enc_m$, it holds that $\bmc_{[1,m]}=\bmu$, $\bmc_{[m+1,m+t+1]}=0^t1$, and $\bmc_{[m+t+2,n]}=\Phi_m(\bmu)$. Let $\bmy\in\cE_t(\bmc)=\cD_t(\bmc)\cup\cI_t(\bmc)\cup\cS_t(\bmc)$. The decoder must recover $\bmu$ from $\bmy$. By comparing $n$ with $\abs{\bmy}$, it distinguishes the deletion, insertion, and substitution cases. Next, it needs to determine whether it can read the message prefix directly or must recover the message using the sketch suffix. \Cref{lem_deldetect,lem_insdetect,lem_subdetect} below give the corresponding rules for deletion, insertion, and substitution, respectively.
\begin{lemma}\label{lem_deldetect}
    Suppose $\bmy\in\cD_t(\bmc)$. If $y_{m+1}=0$, then $\bmy_{[1,m]}=\bmu$. If $y_{m+1}=1$, then $\bmy_{[1,m-t]}\in\cD_t(\bmu)$ and $\bmy_{[m+2,n-t]}=\Phi_m(\bmu)$.
\end{lemma}
\begin{IEEEproof}
Since $\bmy\in\cD_t(\bmc)$, there is some $j\in[0,n-t]$ such that $\bmy=\bmc_{[1,j]}\bmc_{[j+t+1,n]}$. If $j\ge m+1$, the first $m+1$ symbols are unchanged. Thus $y_{m+1}=c_{m+1}=0$ and $\bmy_{[1,m]}=\bmu$. If $j\le m$, then $j+t\le m+t$, which gives $y_{m+1}=c_{m+t+1}=1$. Moreover, we have $\bmy_{[m+2,n-t]}=\Phi_m(\bmu)$. It remains to show $\bmy_{[1,m-t]}\in\cD_t(\bmu)$. If $j\le m-t$, then
$\bmy_{[1,m-t]}=\bmu_{[1,j]}\bmu_{[j+t+1,m]}\in\cD_t(\bmu)$. If $m-t<j\le m$, then
$\bmy_{[1,m-t]}=\bmu_{[1,m-t]}\in\cD_t(\bmu)$. This completes the proof.
\end{IEEEproof}

\begin{lemma}\label{lem_insdetect}
    Suppose $\bmy\in\cI_t(\bmc)$. Then $\bmy_{[1,m+t]}\in\cI_t(\bmu)$. If $y_{m+t+1}\ne 0$, then $\bmy_{[1,m]}=\bmu$. If $y_{m+t+1}=0$, then $\bmy_{[m+2t+2,n+t]}=\Phi_m(\bmu)$.
\end{lemma}
\begin{IEEEproof}
    Since $\bmy\in\cI_t(\bmc)$, there is some $j\in[0,n]$ such that $\bmy=\bmc_{[1,j]}\bma\bmc_{[j+1,n]}$ for some $\bma\in\Sigma_q^t$. If $j\le m$, then $\bmy_{[1,m+t]}=\bmu_{[1,j]}\bma\bmu_{[j+1,m]}\in\cI_t(\bmu)$, $y_{m+t+1}=c_{m+1}=0$, and $\bmy_{[m+2t+2,n+t]}=\Phi_m(\bmu)$. If $j\ge m+t+1$, the first $m+t+1$ symbols in $\bmc$ are unchanged. Therefore, we have $\bmy_{[1,m]}=\bmu$ and $y_{m+t+1}=c_{m+t+1}=1$.

    For every $j>m$, $\bmy_{[1,m]}=\bmu$, so $\bmy_{[1,m+t]}=\bmu\bmy_{[m+1,m+t]}\in\cI_t(\bmu)$. Now suppose $m<j<m+t+1$. In this case, the insertion is inside the marker $0^t1$. Thus, we have $\bmy_{[1,m]}=\bmu$ and $\bmy_{[m+2t+2,n+t]}=\Phi_m(\bmu)$. Notice that $y_{m+t+1}=a_{m+t+1-j}$ may be any symbol in $\Sigma_q$.
\end{IEEEproof}

\begin{lemma}\label{lem_subdetect}
\begin{enumerate}[label=(\roman*), ref=(\roman*)]
    \item If $\bmv\in\cS_t(\bmu)$ and $\bmv\ne\bmu$, then $\bm{z}_{\rm L}(\bmu)\ne\bm z_{\rm L}(\bmv)$ and $\bm{z}_{\rm R}(\bmu)\ne\bm z_{\rm R}(\bmv)$.
    \item Suppose $\bmy\in\cS_t(\bmc)$. If $\bmz_{\rm L}\parenv{\bmy_{[1,m]}}\ne\bmy_{[m+t+2,m+t+1+d_{\rm L}]}$ and $\bmz_{\rm R}\parenv{\bmy_{[1,m]}}\ne\bmy_{[m+t+2+d_{\rm L}+d_{\rm F},n]}$, then $\bmy_{[1,m]}\in\cS_t(\bmu)\setminus\{\bmu\}$ and $\bmy_{[m+t+2,n]}=\Phi_m(\bmu)$. Otherwise, we have $\bmy_{[1,m]}=\bmu$.
\end{enumerate}
\end{lemma}
\begin{IEEEproof}
(i) Let $\bm U,\bm V$ be the $t$-grouped sequences of $\bmu$ and $\bmv$, respectively. Since $\bmu\ne\bmv$, it follows from \Cref{lem_deltaD}  (ii) that
$0<\abs{\lwt{\bmU}-\lwt{\bmV}}\le Q-1<2Q-1$. This implies $\lwt{\bmU}\not\equiv \lwt{\bmV}\pmod{2Q-1}$ and hence $\bmz_{\rm L}(\bmu)\ne\bmz_{\rm L}(\bmv)$.

Next, we prove $\bm{z}_{\rm R}(\bmu)\ne\bm z_{\rm R}(\bmv)$. Suppose on the contrary that $\bmz_{\rm R}(\bmu)=\bmz_{\rm R}(\bmv)$. Then $b_{\bmU}=b_{\bmV}$, which gives
$\theta_{\bmU}=\theta_{\bmV}$ and $G_1(\bmU)=G_1(\bmV)$. Represent $\bmU$ and $\bmV$ in the form
\eqref{eq_reconstruction} with
$\ell=2$. By \Cref{lem_gN}~(i),
$g_{N_m+1}(\bm U)-g_{N_m+1}(\bm V)=Q\kappa$ with $|\kappa|\le2$.
Then the equality $\theta_{\bmU}=\theta_{\bmV}$ implies $\kappa=0$. Now it follows from
\eqref{eq_deltaT} that
$\abs{T(\bm U)-T(\bm V)}=|\Lambda|\le3(Q-1)<p$.
On the other hand, the equality $G_1(\bmU)=G_1(\bmV)$ gives $T(\bm U)\equiv T(\bm V)\pmod p$. Therefore, we have $T(\bm U)=T(\bm V)$. But \eqref{eq_defgbasic} gives
$g_i(\bm U)\equiv U_i\pmod Q$ and $g_i(\bm V)\equiv V_i\pmod Q$ for every $i$. This implies
$\lwt{\bmU}-\lwt{\bmV}\equiv T(\bm U)-T(\bm V)=0\pmod Q$, contrary to the fact that $0<\abs{\lwt{\bmU}-\lwt{\bmV}}<Q$.

\vspace{5pt}
(ii) Let $I=\{i\in[n]:y_i\ne c_i\}$. Since $\bmy\in\cS_t(\bmc)$, it holds that $I$ is contained in an integer interval of size at most $t$. If $I\cap[m]\ne\emptyset$, then
$I\cap[m+t+2,n]=\emptyset$ because an integer interval of size at most $t$ can not intersect both $[m]$ and $[m+t+2,n]$.
Thus we have $\bmy_{[1,m]}\in\cS_t(\bmu)\setminus\{\bmu\}$ and $\bmy_{[m+t+2,n]}=\Phi_m(\bmu)$. Part (i) gives that $\bmz_{\rm L}\parenv{\bmy_{[1,m]}}\ne\bmz_{\rm L}(\bmu)=\bmy_{[m+t+2,m+t+1+d_{\rm L}]}$ and $\bmz_{\rm R}\parenv{\bmy_{[1,m]}}\ne\bmz_{\rm R}(\bmu)=\bmy_{[m+t+2+d_{\rm L}+d_{\rm F},n]}$.

If $I\cap[m]=\emptyset$, then $\bmy_{[1,m]}=\bmu$. Notice that $d_{\rm F}\ge t+1$ because $M_m>Q=q^t$. Therefore, an integer interval of size at most $t$ can intersect at most one of $[m+t+2,m+t+1+d_{\rm L}]$ and $[m+t+2+d_{\rm L}+d_{\rm F},n]$. Consequently, either $\bmz_{\rm L}\parenv{\bmy_{[1,m]}}=\bmz_{\rm L}(\bmu)=\bmy_{[m+t+2,m+t+1+d_{\rm L}]}$ or $\bmz_{\rm R}\parenv{\bmy_{[1,m]}}=\bmz_{\rm R}(\bmu)=\bmy_{[m+t+2+d_{\rm L}+d_{\rm F},n]}$. This completes the proof.
\end{IEEEproof}

Notice that we encoded $\mathsf{S}_m(\bmu)$ into the sequence $\Phi_m(\bmu)\in\Sigma_q^{d_{\rm L}+d_{\rm F}+d_{\rm R}}$. To decode, we need to convert $\Phi_m(\bmu)$ back to $\mathsf{S}_m(\bmu)$. Recall the map $\dig_{q,d}$ defined in \eqref{eq_dig}. For any $\bms\in\Sigma_q^{d_{\rm L}+d_{\rm F}+d_{\rm R}}$, put
\begin{align*}
a_{\rm L}(\bms)&=\dig_{q,d_{\rm L}}^{-1}\parenv{\bms_{[1,d_{\rm L}]}},\quad
 a_{\rm F}(\bms)=\dig_{q,d_{\rm F}}^{-1}\parenv{\bms_{[d_{\rm L}+1,d_{\rm L}+d_{\rm F}]}},\\
 b(\bms)&=\dig_{q,d_{\rm R}}^{-1}\parenv{\bms_{\sparenv{d_{\rm L}+d_{\rm F}+1,d_{\rm L}+d_{\rm F}+d_{\rm R}}}}.
\end{align*}
If $a_{\rm L}(\bms)\ge2Q-1$, $a_{\rm F}(\bms)\ge M_m$, or $b(\bms)\ge5p^9$, define $\Read_m(\bms)=\perp$. Otherwise, put $\nu_j(\bms)=\floorenv{b(\bms)/(5p^{j-1})}\bmod p$ for $j\in[9]$ and define $\Read_m(\bms)=\parenv{a_{\rm L}(\bms),b(\bms)\bmod{5},a_{\rm F}(\bms),\nu_1(\bms),\ldots,\nu_9(\bms)}$. It is clear that $\Read_m(\bms)\in\parenv{\mathbb{Z}_{2Q-1}\times\mathbb{Z}_5\times\mathbb{Z}_{M_m}\times\mathbb{Z}_p^9}\cup\{\perp\}$.
\begin{lemma}\label{lem_inversePhi}
    For any $\bmu\in\Sigma_q^m$, it holds that $\Read_m\parenv{\Phi_m(\bmu)}=\mathsf{S}_m(\bmu)$.
\end{lemma}
\begin{IEEEproof}
Recall that $\Phi_m(\bmu)=\bm{z}_{\rm L}(\bmu)\bm{z}_{\rm F}(\bmu)
\bm{z}_{\rm R}(\bmu)$, where $\bm{z}_{\rm L}(\bmu),\bm{z}_{\rm F}(\bmu),\bm{z}_{\rm R}(\bmu)$ are defined in \eqref{eq_zLzFzR}. Clearly, we have $\lwt{\bm U}\bmod{2Q-1}=\dig^{-1}_{q,d_{\rm L}}\parenv{\bm{z}_{\rm L}(\bmu)}=a_{\rm L}\parenv{\Phi_m(\bmu)}$, $F(\bm U)\bmod{M_m}=\dig^{-1}_{q,d_{\rm F}}\parenv{\bm{z}_{\rm F}(\bmu)}=a_{\rm F}\parenv{\Phi_m(\bmu)}$ and $b_{\bmU}=\dig^{-1}_{q,d_{\rm R}}\parenv{\bm{z}_{\rm R}(\bmu)}=b\parenv{\Phi_m(\bmu)}$.
Moreover, it is easy to verify that $\theta_{\bmU}=b_{\bmU}\bmod 5$ and
$\nu_j^{\bmU}=\lfloor{b_{\bmU}}/(5p^{j-1})\rfloor\bmod{p}$ for every $j\in[9]$.
By the definition of $\Read_m$, it holds that $\Read_m\parenv{\Phi_m(\bmu)}=\mathsf{S}_m(\bmu)$.
\end{IEEEproof}

With \Cref{lem_deldetect,lem_insdetect,lem_subdetect,lem_inversePhi} in hand, \Cref{alg_decoder2} defines the decoder $\Dec_m:\Sigma_q^*\to\Sigma_q^m\cup\{\perp\}$, where $\perp$ denotes failure. The correctness of \Cref{alg_decoder2} is proved in \Cref{prop_decoder2} below.
\begin{algorithm*}[!t]
\DontPrintSemicolon
\SetAlgoLined
\KwIn {A received sequence $\bmy\in\Sigma_q^*$. Use the parameters of Construction~\ref{cons_systematic}.}
\KwOut {A message $\bmu\in\Sigma_q^m$, or $\perp$ for failure.}
\textbf{Initialization:}\;
$n^\prime\gets \abs{\bmy}$; $\bmu\gets\perp$; $\bms\gets\perp$; $\bm\theta\gets\perp$.\;
\eIf{$n^\prime=n-t$}
{
\eIf{$y_{m+1}=0$}
{$\bmu\gets\bmy_{[1,m]}$}
{
$\bms\gets\bmy_{[m+2,n^\prime]}$;
$\bmv\gets\bmy_{[1,m-t]}$
}
}
{
\eIf{$n^\prime=n+t$}
{
\eIf{$y_{m+t+1}\ne 0$}
{$\bmu\gets\bmy_{[1,m]}$}
{
$\bms\gets\bmy_{[m+2t+2,n^\prime]}$;
$\bmv\gets\bmy_{[1,m+t]}$
}
}
{
\If{$n^\prime=n$}
{
$\bmv\gets\bmy_{[1,m]}$\;
\eIf{$\bmz_{\rm L}\parenv{\bmv}=\bmy_{[m+t+2,m+t+1+d_{\rm L}]}$ or $\bmz_{\rm R}\parenv{\bmv}=\bmy_{[m+t+2+d_{\rm L}+d_{\rm F},n]}$}
{$\bmu\gets\bmy_{[1,m]}$}
{
$\bms\gets\bmy_{[m+t+2,n^\prime]}$
}
}
}
}
\If{$\bms\ne\perp$}
{$\bm\theta\gets\Read_m(\bms)$}
\If{$\bm\theta\ne\perp$}
{$\bmu\gets\Dec_{m,\bm\theta}\parenv{\bmv}$\tcp*{Use \Cref{alg_decoder1}}}
\If{$\bmu\ne\perp$}
{
\If{$\bmy\notin\cE_t(\Enc_m(\bmu))$}
{$\bmu\gets\perp$}
}
\Return{$\bmu$}
\caption{$\Dec_{m}$: Decoder corresponding to $\Enc_m$}
\label{alg_decoder2}
\end{algorithm*}

\begin{proposition}\label{prop_decoder2}
If $\bmy\in\cE_t\parenv{\Enc_m(\bmu)}$ for some $\bmu\in\Sigma_q^m$, the decoder outputs $\bmu$. Otherwise, it outputs the symbol $\perp$.
\end{proposition}
\begin{IEEEproof}
Put $n^{\prime}=|\bmy|$. We first describe \Cref{alg_decoder2}. If $n^{\prime}\notin\{n-t,n,n+t\}$, the decoder returns $\perp$. Otherwise, it either takes the prefix of length $m$ as the candidate $\bmu$, or selects the suffix $\bms$ of length $d_{\rm L}+d_{\rm F}+d_{\rm R}$ and the prefix $\bmv$ of length $m-t$, $m+t$, or $m$, according to $n^\prime$. In the latter case, it computes $\bm\theta=\Read_m(\bms)$. If $\bm\theta=\perp$, then $\bmu$ keeps its initial value $\perp$. Otherwise, it sets $\bmu=\Dec_{m,\bm\theta}(\bmv)$ using
\Cref{alg_decoder1}. This call returns $\perp$ if no candidate
tested by the decoder has sketch value $\bm\theta$.
Finally, if $\bmu\ne\perp$, the decoder checks whether
$\bmy\in\cE_t(\Enc_m(\bmu))$.
It returns $\bmu$ if this condition holds, and returns $\perp$
otherwise.

Now suppose $\bmy\in\cE_t(\Enc_m(\bmu))$ for a message $\bmu\in\Sigma_q^m$.  Then $n^{\prime}\in\{n-t,n,n+t\}$. We show that the candidate before the final test is $\bmu$. Put $\bmc=\Enc_m(\bmu)$.

If $n^{\prime}=n-t$, then $\bmy\in\cD_t(\bmc)$. By \Cref{lem_deldetect}, $y_{m+1}\in\{0,1\}$. If $y_{m+1}=0$, the decoder takes $\bmy_{[1,m]}=\bmu$. If $y_{m+1}=1$, the same lemma gives $\bms=\bmy_{[m+2,n^{\prime}]}=\Phi_m(\bmu)$ and $\bmv=\bmy_{[1,m-t]}\in\cD_t(\bmu)$.
By \Cref{lem_inversePhi}, $\Read_m(\bms)=\mathsf{S}_m(\bmu)$. \Cref{prop_decoder1}, with original length $m$, ensures that the call to \Cref{alg_decoder1} returns $\bmu$.

If $n^{\prime}=n+t$, then $\bmy\in\cI_t(\bmc)$. By \Cref{lem_insdetect}, $y_{m+t+1}\ne0$ implies $\bmy_{[1,m]}=\bmu$, which is the candidate selected by the decoder. If $y_{m+t+1}=0$, that lemma gives $\bms=\bmy_{[m+2t+2,n^{\prime}]}=\Phi_m(\bmu)$ and $\bmv=\bmy_{[1,m+t]}\in\cI_t(\bmu)$. Again, \Cref{lem_inversePhi} gives $\Read_m(\bms)=\mathsf{S}_m(\bmu)$. Now \Cref{prop_decoder1} ensures that the call to \Cref{alg_decoder1} returns $\bmu$.

If $n^{\prime}=n$, then $\bmy\in\cS_t(\bmc)$. Put $\bmv=\bmy_{[1,m]}$. If $\bmz_{\rm L}(\bmv)=\bmy_{[m+t+2,m+t+1+d_{\rm L}]}$ or $\bmz_{\rm R}(\bmv)=\bmy_{[m+t+2+d_{\rm L}+d_{\rm F},n]}$, \Cref{lem_subdetect}(ii) gives $\bmv=\bmu$. Thus reading the prefix is correct. Otherwise, the same lemma gives $\bms=\bmy_{[m+t+2,n]}=\Phi_m(\bmu)$ and $\bmv\in\cS_t(\bmu)\setminus\{\bmu\}$. Hence \Cref{lem_inversePhi} gives $\Read_m(\bms)=\mathsf{S}_m(\bmu)$, and \Cref{prop_decoder1} again ensures that the call to \Cref{alg_decoder1} returns $\bmu$.

In all three cases, the candidate is the original message $\bmu$. The final test succeeds because $\bmy\in\cE_t(\Enc_m(\bmu))$ by assumption. This argument applies to every message whose codeword can produce $\bmy$. Since the decoder has a single output, two distinct messages can not both satisfy this condition.

Finally, suppose that $\bmy\notin\cE_t(\Enc_m(\bmu))$ for every $\bmu\in\Sigma_q^m$. If Lines 3--32 produce a candidate in $\Sigma_q^m$, the final test rejects it. If no candidate is found, the decoder returns $\perp$. When $n^{\prime}\notin\{n-t,n,n+t\}$, no search branch is entered and the output is also $\perp$. All tests and searches are finite, so the decoder terminates and returns $\perp$ whenever there is no possible original message. This completes the proof.
\end{IEEEproof}

\section{Conclusion}\label{sec_conclusion}
We constructed $q$-ary codes correcting one $t$-burst deletion,
insertion, or substitution, with redundancy $\log n+O_{q,t}(1)$ bits
for every fixed $q\ge2$ and $t\ge1$. The sketch $\mathsf{S}_n$ is
defined for every sequence length $n>t$ and has $O_{q,t}(n)$ possible
values. The proof of unique recovery uses the weighted sum $F$ of
the accumulative differential entries and power sums of multisets
of bounded size. A largest set of sequences with a common sketch
value gives the first code construction.

For every prescribed message length $m>t$, we also gave a systematic encoder $\bmu\mapsto\bmu\,0^t1\,\Phi_m(\bmu)$ and a decoding algorithm. The marker $0^t1$ and the structure of $\Phi_m(\bmu)$ allow the decoder to choose between reading the message prefix directly
and using the intact sketch suffix to correct the selected received prefix. The systematic code also has redundancy of $\log n+O_{q,t}(1)$ bits, where $n$ is its codeword length. The lower bound for correcting one substitution shows that the
redundancy of both constructions is optimal up to an additive constant depending only on $q$ and $t$.

Reducing the additive constant would improve the redundancy at short codeword lengths. For $q=2$, $t=1$, and $m=1000$, the systematic code uses $55$ redundant bits, of which $34$ are used to store $\bm{z}_{\rm R}(\bmu)$. Further reductions in the moduli or the number of power sums may lower this cost.

\bibliographystyle{IEEEtran}
\bibliography{ref}

@article{Levenshtein1966,
  author = {Levenshtein, Vladimir I.},
  title = {Binary {C}odes {C}apable of {C}orrecting {D}eletions, {I}nsertions, and {R}eversals},
  journal = {Soviet Physics Doklady},
  volume = {10},
  number = {8},
  pages = {707--710},
  year = {1966},
  note = {Translated from Doklady Akademii Nauk SSSR, vol. 163, no. 4, pp. 845--848, 1965}
}

@ARTICLE{Lara2010SIAM,
  author={Lara Dolecek and Venkat Anantharam},
  journal={SIAM J. Discrete Math.}, 
  title={Repetition {E}rror {C}orrecting {S}ets: {E}xplicit {C}onstructions and {P}refixing {M}ethods}, 
  year={2010},
  volume={23},
  number={4},
  pages={2120--2146}
  }

@article{Schoeny2017IT,
  author = {Schoeny, Clayton and Wachter-Zeh, Antonia and Gabrys, Ryan and Yaakobi, Eitan},
  title = {Codes {C}orrecting a {B}urst of {D}eletions or {I}nsertions},
  journal = {IEEE Trans. Inf. Theory},
  volume = {63}, 
  number = {4}, 
  pages = {1971--1985},
  month ={Apr.}, 
  year = {2017}
}

@article{Heckel2019DNA,
  author = {Heckel, Reinhard and Mikutis, Gediminas and Grass, Robert N.},
  title = {A {C}haracterization of the {DNA} {D}ata {S}torage {C}hannel},
  journal = {Sci. Rep.},
  volume = {9},
  number = {1},
  pages = {9663},
  month ={Jul.},
  year = {2019}
}

@article{Cai2021SingleEdit,
  author = {Cai, Kui and Chee, Yeow Meng and Gabrys, Ryan and Kiah, Han Mao and Nguyen, Tuan Thanh},
  title = {Correcting a {S}ingle {I}ndel/{E}dit for {DNA}-{B}ased {D}ata {S}torage: {L}inear-{T}ime {E}ncoders and {O}rder-{O}ptimality},
  journal = {IEEE Trans. Inf. Theory},
  volume = {67},
  number = {6},
  pages = {3438--3451},
  month ={Jun.},
  year = {2021}
}

@article{Gabrys2023IT,
  author = {Gabrys, Ryan and Guruswami, Venkatesan and Ribeiro, Joao and Wu, Ke},
  title = {Beyond {S}ingle-{D}eletion {C}orrecting {C}odes: {S}ubstitutions and {T}ranspositions},
  journal = {IEEE Trans. Inf. Theory},
  volume = {69},
  number = {1},
  pages = {169--186},
  month ={Jan.},
  year = {2023}
}

@article{Park2025DNA,
  author = {Park, Jiyeon and Jeon, Ha Hyeon and Lee, Jeong Wook and Park, Hosung},
  title = {Sequence {A}nalysis and {D}ecoding {W}ith {E}xtra {L}ow-{Q}uality {R}eads for {DNA} {D}ata {S}torage},
  journal = {Bioinformatics},
  volume = {41},
  number = {6},
  pages = {btaf335},
  month ={Jun.},
  year = {2025}
}

@article{SunGeburstedit2025IT,
  author = {Sun, Yubo and Ge, Gennian},
  title = {Codes for {C}orrecting a {B}urst of {E}dits {U}sing {W}eighted-{S}ummation {VT} {S}ketch},
  journal = {IEEE Trans. Inf. Theory},
  volume = {71}, 
  number = {3}, 
  pages = {1631--1646},
  month ={Mar.}, 
  year = {2025}
}

@article{SunGepartition2026IT,
  author = {Sun, Yubo and Ge, Gennian},
  title = {Correcting {E}rrors {T}hrough {P}artitioning and {B}urst-{D}eletion {C}orrection},
  journal = {IEEE Trans. Inf. Theory},
  volume = {72}, 
  number = {3},
  pages = {1654--1666},
  month ={Mar.}, 
  year = {2026}
}

@book{HuffmanPless2003,
  author = {Huffman, W. Cary and Pless, Vera},
  title = {Fundamentals of Error-Correcting Codes},
  publisher = {Cambridge University Press},
  address = {Cambridge, U.K.}, 
  year = {2003}
}

@book{Macdonald1995,
  author = {Macdonald, I. G.},
  title = {Symmetric Functions and Hall Polynomials},
  edition = {2}, 
  series = {Oxford Mathematical Monographs},
  publisher = {Oxford University Press},
  address = {Oxford, U.K.}, 
  year = {1995}
}

@INPROCEEDINGS{Saowapa1999,
  author={Saowapa, K. and Kaneko, H. and Fujiwara, E.},
  booktitle={Proc. IEEE Int. Symp. Defect Fault Tolerance VLSI Syst. (EFT)}, 
  title={Systematic {D}eletion/{I}nsertion {E}rror {C}orrecting {C}odes with {R}andom {E}rror {C}orrection {C}apability}, 
  year={1999},
  month={Nov.},
  pages={284--292},
  address={Albuquerque, NM, USA}
  }

@inproceedings{Nguyen2026ISIT,
  author = {Nguyen, Tuan Thanh and Siegel, Paul H. and Cai, Kui and Chee, Yeow Meng},
  title = {Nonbinary {S}ingle-{E}dit {C}orrecting {C}odes {U}sing {B}alanced {U}nary {T}ransformation},
  booktitle={Proc. IEEE Int. Symp. Inf. Theory (ISIT)},
  year = {2026},
  month={Jun.},
  pages={1--6},
  address={Guangzhou, China}
}
\end{document}